\documentclass[11pt]{article}
\usepackage[utf8]{inputenc}
\usepackage[margin=1in]{geometry}
\usepackage{amsmath,amssymb,amsthm}
\usepackage{graphicx}
\usepackage{booktabs}
\usepackage{multirow}
\usepackage{algorithm}
\usepackage{algpseudocode}
\usepackage[numbers,sort&compress]{natbib}
\usepackage[hidelinks]{hyperref}
\usepackage{placeins}

\algrenewcommand\algorithmicrequire{\textbf{Input:}}

\newtheorem{proposition}{Proposition}
\newtheorem{lemma}{Lemma}
\newcommand{\step}[1]{\par\smallskip\noindent\textit{Step #1.}\ }

\newcommand{\R}{\mathbb{R}}
\newcommand{\E}{\mathbb{E}}
\newcommand{\Ind}{\mathbf{1}}
\newcommand{\bx}{\mathbf{x}}
\newcommand{\bc}{\mathbf{c}}
\newcommand{\bbeta}{\boldsymbol{\beta}}

\title{An Extreme Learning Machine for Nonlinear Hawkes Processes}
\author{
  \textbf{Jashwanth Mummalaneni}\\
  Department of Management Studies\\
  Indian Institute of Science, Bangalore\\
  \texttt{jashwanth537@gmail.com}
  \and
  \textbf{Shashi Jain}\\
  Department of Management Studies\\
  Indian Institute of Science, Bangalore\\
  \texttt{shashijain@iisc.ac.in}
}
\date{\today}

\begin{document}
\maketitle

\begin{abstract}

{We propose an estimator for multivariate nonlinear Hawkes processes, in which past events may excite or inhibit future ones. It keeps the flexibility of neural networks but, unlike neural temporal point process models, retains interpretable kernels and branching ratios, and it replaces nonconvex training by a convex program. The kernels and the possibly time-varying base intensities are single hidden layer networks whose hidden weights are drawn at random and frozen, as in an extreme learning machine, so the predictor is linear in the output weights. Under the link $\max(\lambda, 0)$ the exact log-likelihood is then concave, as for point process generalized linear models, and Newton's method maximizes it in a few steps. With a probit activation the compensator splits into a closed-form term and the negative mass of the predictor, which an adaptive grid evaluates with a certified error bound. The final Newton matrix gives standard errors for the branching ratios and pointwise bands for the kernels at no extra cost, and in simulations the intervals for the branching ratios cover at close to their nominal level under both excitation and inhibition. In held-out comparisons with the \texttt{tick} library, the estimator is more accurate than the expectation maximization estimator on smooth kernels, and than the Wiener--Hopf estimator under inhibition, which the learners restricted to nonnegative kernels cannot represent. On two bivariate processes it has the lowest kernel error of all learners, and keeping the negative mass rather than dropping it lowers that error by up to $47\%$ under inhibition. On the benchmarks of the neural network model NNNH, where we refit it, the estimator is at least as accurate and two to three orders of magnitude faster. It is available in the open-source package \texttt{hawkelm}.}
\end{abstract}

\section{Introduction}

The Hawkes process introduced by \citet{hawkes1971} is a point process whose intensity depends on the history of past events. Its self-exciting structure has made it a standard tool in seismology \citep{ogata1999}, high-frequency finance \citep{bacry2015}, social network activity \citep{zhou2013}, neuroscience \citep{reynaudbouret2013} and epidemiology. In its original linear form, the intensity is a sum of a base rate and kernel responses to past events, and the modeling task is the estimation of the base intensity and the kernels.

A parametric kernel such as the exponential or power law is easy to fit but rarely flexible enough for real data. A large body of work therefore estimates the kernels nonparametrically. Examples include the expectation maximization method of \citet{lewis2011}, the majorization approach of \citet{zhou2013}, and the Wiener-Hopf method of \citet{bacry2014}. Linear Hawkes processes cannot represent inhibition: a negative kernel could push the sum of the base rate and the kernel responses below zero after an event, and a negative rate of events has no meaning. Nonlinear Hawkes processes address this by passing the linear predictor through a link function $\Psi$, which allows kernels to take negative values while the observed intensity is kept nonnegative \citep{bremaud1996}. Maximum likelihood estimators for exponential kernels with inhibition were studied by \citet{bonnet2021, bonnet2022}, and \citet{wang2016} learned a nonparametric monotone link from data. Nonparametric estimators also exist for processes with inhibition. The Markovian method of \citet{lemonnier2014} expands the kernels and a time-varying base intensity on exponential bases and maximizes a relaxation of the log-likelihood that drops the positive part of the link. The reproducing kernel Hilbert space estimator of \citet{bonnet2025} smooths the link $\max(x, 0)$ and computes the compensator by a Riemann sum, with bounds on both errors. The Bayesian estimator of \citet{sulem2024} comes with posterior concentration rates. The same model class, a link applied to a predictor linear in the coefficients of basis-expanded history filters, is the point process generalized linear model of neuroscience \citep{truccolo2005}. Its log-likelihood is concave whenever the link is convex and log-concave \citep{paninski2004}.

\citet{joseph2023} proposed the Neural Network for Nonlinear Hawkes (NNNH) model, which represents each kernel and each base intensity as a feed-forward network and fits all networks jointly by maximizing the log-likelihood with stochastic gradient descent. The networks can represent general kernels, but training is nonconvex, requires an unbiased gradient estimator and careful tuning, and is slow. The log-likelihood needs the intensity at every event, and the intensity at an event sums the kernel over all earlier events. With $N$ events this is about $N^2/2$ kernel evaluations, so doubling the data quadruples the cost of each pass.

{A second line of work, in machine learning, leaves the Hawkes form altogether. The recurrent marked temporal point process \citep{du2016rmtpp} and the neural Hawkes process \citep{mei2017neural} compute the intensity from the hidden state of a recurrent network that reads the event history, and the Transformer Hawkes process \citep{zuo2020transformer} replaces the recurrent network by self-attention; \citet{shchur2021review} review these neural temporal point processes. They can capture interactions between past events that no sum of kernels represents, and they are evaluated mainly on prediction. Their intensity is not a sum of kernel responses, however, so they return no kernel for a pair of dimensions and no branching ratio, and their nonconvex training gives no standard errors. Our estimator, like NNNH, keeps the Hawkes form: it returns kernels, base intensities and branching ratios that can be read and compared, together with their standard errors.}

We keep the network representation of NNNH but change how it is trained. We use a single hidden layer with a probit activation and freeze it at random values, so that only the linear output weights are learned. This is an extreme learning machine \citep{huang2006}, a regression on random features \citep{rahimi2007}, and with the hidden layer frozen the predictor is linear in the output weights. We take the observed intensity to be its positive part, $\max(\lambda, 0)$, a convex and log-concave link, so the exact log-likelihood is concave in those weights \citep{paninski2004}. Its global maximum is then found by a short Newton iteration rather than by stochastic gradient descent. The probit activation also has a closed-form integral. The compensator is therefore a closed-form term plus the integral of the negative part of the predictor, the negative mass, which we compute on a time grid.
Figure~\ref{fig:method} shows these pieces in one sample.

Our contributions are as follows.
\begin{itemize}
\item An estimator for multivariate nonlinear Hawkes processes under the link $\max(\lambda, 0)$ whose exact log-likelihood is concave in the fitted weights. An active grid computes the negative mass only in the cells where the predictor can come near zero, and checks that the skipped cells change the gradient at the estimate by at most the stopping tolerance.
\item A data-driven ridge penalty on the kernel weights that is invariant to the choice of time unit. Its strength is calibrated to the information in one event and increases with feature overlap, limiting the kernel to a prescribed number of effective degrees of freedom. The penalty also regularizes the kernel where the data provide little information, such as short lags under strong inhibition, where events are unlikely to occur.
\item Random features that decay with the lag, which make the cost linear in the number of events and keep a time-varying base intensity separate from the kernels (Section~\ref{sec:features}).
\item Standard errors for the branching ratios and pointwise bands for the kernels, at no extra cost after the fit, with their coverage checked by simulation.
\item {A held-out comparison with four estimators of the \texttt{tick} library, among them the expectation maximization and Wiener--Hopf estimators, over $200$ realizations per process and on bivariate processes with mixed excitation and inhibition, together with the simulated benchmarks of NNNH.}
\item The open-source \texttt{numpy}/\texttt{scipy} package \texttt{hawkelm}, with a \texttt{tick}-compatible interface, and code that reproduces every table and figure.

\end{itemize}

The paper is organized as follows. Section \ref{sec:prelim} defines the nonlinear Hawkes process and its log-likelihood. Section \ref{sec:method} describes the extreme learning machine estimator and the estimation procedure. Section \ref{sec:experiments} reports the results on the simulated data. Section \ref{sec:conclusion} summarizes the findings and states the limitations. The appendix gives the proofs and the details of the active grid, the notation, the experimental settings and a sensitivity study.

\section{Preliminary definitions}
\label{sec:prelim}

\begin{figure}[htbp]
\centering
\includegraphics[width=\linewidth]{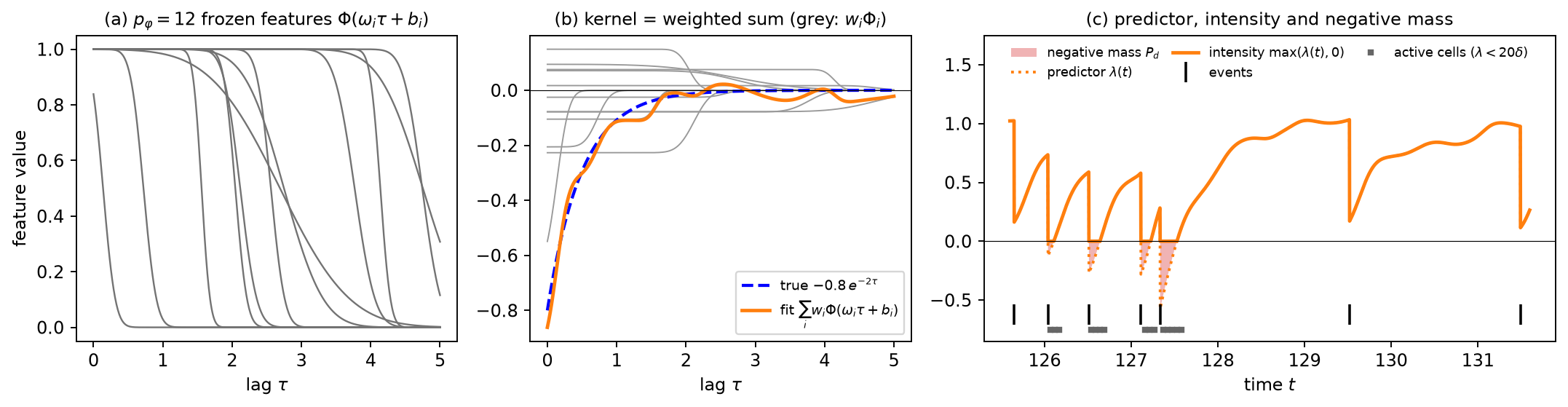}
\caption{How the estimator works, on the first realization of the strong-inhibition process $\varphi(\tau) = -0.8\,e^{-2\tau}$, $\mu = 1$, $T = 4000$ of Table~\ref{tab:coverage}. (a) The $p_\varphi = 12$ frozen probit features of the kernel, drawn once (Section~\ref{sec:features}) and never trained. (b) The fitted kernel (orange) is the weighted sum of these features. The grey curves are the weighted features $w_i\,\Phi(\omega_i\tau + b_i)$, and the dashed blue curve is the true kernel. (c) Each event (black tick) pulls the predictor $\lambda$ (dotted) down. Where it is negative the intensity $\max(\lambda, 0)$ (solid) is zero, and the area between $\lambda$ and zero (red) is the negative mass $P_d$ of Section~\ref{sec:concave}. The active grid of Section~\ref{sec:active} builds design rows only for the cells marked in grey, where the fitted predictor is below $20\delta$.}
\label{fig:method}
\end{figure}

\paragraph{The Hawkes process.}
Let $N(t)$ be a $D$-dimensional counting process on $[0,T)$ with events $\mathcal{E} = (t_n, d_n)_{n \ge 1}$ in time order, where $t_n$ is the time of the $n$th event and $d_n \in \{1,\dots,D\}$ its type. Write $t^d_1 < \dots < t^d_{N_d(T)}$ for the event times of type $d$, and $N_d(t)$ for their number before $t$. The conditional intensity of dimension $d$ is
\begin{equation}
\lambda^*_d(t) = \lim_{\Delta t \to 0} \frac{\E\!\left[N_d(t+\Delta t) - N_d(t) \mid \mathcal{H}_{t^-}\right]}{\Delta t},
\end{equation}
where $\mathcal{H}_{t^-}$ is the history up to $t$. In words, $\lambda^*_d(t)\,\Delta t$ is the probability of an event of type $d$ in the short interval $[t, t + \Delta t)$, given everything that happened before $t$. For a nonlinear Hawkes process this intensity is written as a link function $\Psi_d: \R \to \R_+$ applied to a linear predictor,
\begin{equation}
\label{eq:intensity}
\lambda^*_d(t) = \Psi_d\!\big(\lambda_d(t)\big), \qquad
\lambda_d(t) = \mu_d(t) + \sum_{j=1}^{D} \sum_{\{k \,:\, t^j_k < t\}} \varphi_{dj}\big(t - t^j_k\big).
\end{equation}
Here $\mu_d(t)$ is the base intensity of dimension $d$, the rate of events not caused by earlier events, and $\varphi_{dj}$ is the kernel from dimension $j$ into dimension $d$: an event of type $j$ adds $\varphi_{dj}(\tau)$ to the predictor of type $d$ a time $\tau$ later. The kernel is defined for $\tau > 0$ only, since only past events matter. When $\Psi_d$ is the identity the process is linear and the kernels must be nonnegative. When $\Psi_d$ is nonlinear the kernels may take negative values, which models inhibition, while $\Psi_d$ keeps the observed intensity nonnegative. A common choice, which we use throughout, is $\Psi_d(x) = \max(x, 0)$ \citep{bonnet2021}. We call $\lambda_d$ the predictor, which may be negative, and $\lambda^*_d = \max(\lambda_d, 0)$ the intensity, the rate at which events occur. Figure~\ref{fig:method}(c) shows both on one sample, the predictor as a dotted line and the intensity as a solid line.

\paragraph{Log-likelihood.}
Let $\theta$ collect the parameters of the base intensities $\mu_d$ and the kernels $\varphi_{dj}$. The log-likelihood of the events $\mathcal{E}$ is
\begin{equation}
\label{eq:ll}
\mathcal{L}(\theta, \mathcal{E}) = \sum_{d=1}^{D} \left[ \sum_{n \,:\, d_n = d} \log \lambda^*_d(t_n) - \int_0^T \lambda^*_d(s)\, ds \right].
\end{equation}
The integral is the compensator. For a general parametric kernel this objective is not concave in $\theta$, and even the exponential kernel gives a nonconcave surface \citep{joseph2023}. The estimator in the next section is built so that \eqref{eq:ll} becomes concave in the trained parameters.

\section{The extreme learning machine estimator}
\label{sec:method}

\subsection{Probit networks with a frozen hidden layer}

We model the base intensity and each kernel as a single hidden layer network with a probit activation, that is with the standard normal cumulative distribution $\Phi(z) = \int_{-\infty}^{z} \phi(u)\,du$, where $\phi$ is the standard normal density. For the base intensity of dimension $d$,
\begin{equation}
\mu_d(t) = c_{d,0} + \sum_{i=1}^{p_\mu} c_{d,i}\, \Phi(v_i\, t + a_i),
\end{equation}
and for each kernel,
\begin{equation}
\label{eq:kernel}
\varphi_{dj}(\tau) = \sum_{i=1}^{p_\varphi} w_{dj,i}\, \Phi(\omega_i\, \tau + b_i).
\end{equation}
In an extreme learning machine the hidden layer weights $\{v_i, a_i\}$ and $\{\omega_i, b_i\}$ are drawn once from a fixed distribution and are not trained \citep{huang2006}. Only the output weights $c_{d,i}$ and $w_{dj,i}$ are estimated. The probit is smooth and bounded, signed combinations of a few units give monotone and bump-shaped responses, and it has the antiderivative
\begin{equation}
\label{eq:G}
\int \Phi(z)\, dz = G(z) := z\,\Phi(z) + \phi(z),
\end{equation}
which we use for the compensator. The estimator is not tied to the probit. The concavity of the next subsections comes from the predictor being linear in the output weights, and other activations whose integral has a closed form, such as the logistic function with the softplus as antiderivative, give the same concave maximization problem.

\subsection{Random feature construction}
\label{sec:features}

 The random hidden weights decide where the features change, so they must be drawn where the kernels and the base intensity change. A kernel unit $\Phi(\omega_i\tau + b_i)$ with $\omega_i < 0$ is close to one at short lags and close to zero at long lags. We call the lag interval over which it falls from about $1$ to about $0$ its transition, and draw the centre $m_i$ and width $\ell_i$ of each transition:
\begin{itemize}

\item
the centres uniformly over a lag horizon $\bar\tau$, a few times the expected memory of the kernel, $m_i \sim \mathcal{U}(0, \bar\tau)$;
\item
the widths between $\bar\tau/p_\varphi$ and $\bar\tau$ on a log scale, $\ell_i \sim \log\mathcal{U}(\bar\tau/p_\varphi, \bar\tau)$, so that some features capture sharp changes and others slow ones;
\item
then $\omega_i = -2 z^\star/\ell_i$ and $b_i = -\omega_i m_i$ with $z^\star = 3$, so that the unit falls from $\Phi(3) \approx 0.999$ to $\Phi(-3) \approx 0.001$ across the interval of width $\ell_i$ centred at $m_i$.
\end{itemize}
Since every feature falls to zero, so does every kernel. Its integral, the branching ratio of Section~\ref{sec:branching}, is then finite, and events further back than a fixed lag $\tau_{\max}$ change the predictor by a negligible amount, so they can be skipped (Appendix~\ref{app:scale}). For the base intensity we draw slopes $v_i \sim \mathcal{U}(0, 5/T)$ and offsets $a_i \sim \mathcal{U}(-3, 0)$. Each base unit $\Phi(v_i t + a_i)$ then changes slowly across the window, and together they can follow slow trends and periodic shapes.

The decaying basis also keeps a time-varying base intensity apart from the kernels. Take a unit that rises instead, $\omega_i > 0$. At long lags it equals one, so its history sum $H_{dj,i}(t)$ counts nearly all past events of type $j$, about $\bar\lambda_j t$ at time $t$, a straight line rising across the window. A base unit with a small slope is also close to a straight line over the window. The likelihood then cannot tell whether a slow rise of the rate comes from the base or from this kernel feature, and the fit can split the trend between them in any proportion. A decaying unit is zero at long lags, so its history sum counts only the events of the last few time units. It goes up and down with recent activity but has no trend, and a slow change of the rate can only come from the base network.

\begingroup
\paragraph{Choosing the horizon.} The horizon $\bar\tau$ is the one setting that requires a guess of the time scale of the kernels. A horizon that is too short truncates the kernel, since every feature is close to zero beyond $\bar\tau$. One that is too long spends units on lags where the kernel is zero and widens the narrowest feature, $\bar\tau/p_\varphi$, which lowers the resolution at short lags. The fit itself shows whether the horizon was long enough. The integral of the fitted kernel over the last quarter of the horizon,
\begin{equation}
\label{eq:tailint}
\hat\theta_{dj} = \int_{3\bar\tau/4}^{\bar\tau} \hat\varphi_{dj}(\tau)\, d\tau
 = \sum_{i=1}^{p_\varphi} \hat w_{dj,i}\,
   \frac{G(\omega_i\bar\tau + b_i) - G(\tfrac34\omega_i\bar\tau + b_i)}{\omega_i},
\end{equation}
is linear in the weights, so its standard error follows from \eqref{eq:cov} as in Section~\ref{sec:se}. If $|\hat\theta_{dj}|$ exceeds about twice its standard error, the kernel has not decayed within the horizon, and the fit can be repeated with a longer $\bar\tau$, for instance doubled. A test on the signed integral, rather than on the absolute mass of the fitted kernel, does not mistake the sampling ripple of the estimate for memory. Both $\hat\theta_{dj}$ and its standard error are integrals over lags that scale with $\bar\tau$, so the check gives the same answer in every unit of time, and since a fit takes milliseconds it costs little. We have not automated it; in the experiments of Section~\ref{sec:experiments} the horizon is set as in Table~\ref{tab:dgp}.
\endgroup

\subsection{A concave log-likelihood}
\label{sec:concave}

Substituting the two networks into the linear predictor of \eqref{eq:intensity} and exchanging the sum over past events with the sum over hidden units gives
\begin{equation}
\lambda_d(t) = c_{d,0} + \sum_{i=1}^{p_\mu} c_{d,i}\, \Phi(v_i t + a_i)
+ \sum_{j=1}^{D} \sum_{i=1}^{p_\varphi} w_{dj,i} \underbrace{\sum_{\{k \,:\, t^j_k < t\}} \Phi\!\big(\omega_i (t - t^j_k) + b_i\big)}_{H_{dj,i}(t)}.
\end{equation}
Exchanging the two sums gathers, for each unit $i$, its responses to all past events of type $j$ into one history sum $H_{dj,i}(t)$, which the weight $w_{dj,i}$ multiplies; $d$ is the target dimension, whose predictor the sum enters, and $j$ the source dimension, whose past events it sums.

Collect the output weights of dimension $d$ into a vector $\bbeta_d$ and the matching features into $\bx_d(t) = \big[\,1,\ \Phi(v_i t + a_i),\ H_{dj,i}(t)\,\big]$, so that $\lambda_d(t) = \bbeta_d^\top \bx_d(t)$. The weights $\bbeta_d$ and the features $\bx_d(t)$ each have $q = 1 + p_\mu + D p_\varphi$ entries: one for the constant, $p_\mu$ for the base units, and $p_\varphi$ for the kernel units of each of the $D$ source dimensions. The features depend on the data and on the frozen hidden layer but not on $\bbeta_d$, so the predictor is linear in the parameters we estimate. The probit builds the features, whereas the link $\max(\cdot, 0)$ of \eqref{eq:intensity} acts on the predictor.

\paragraph{The integral of the predictor.} Each feature integrates in closed form. For a kernel unit $i$ and a past event $t^j_k$, the substitution $u = \omega_i (s - t^j_k) + b_i$ and \eqref{eq:G} give
\begin{equation}
\int_{t^j_k}^{T} \Phi\big(\omega_i (s - t^j_k) + b_i\big)\, ds
= \frac{G\big(\omega_i (T - t^j_k) + b_i\big) - G(b_i)}{\omega_i},
\end{equation}
and the base units integrate in the same way. The integral of the predictor is therefore linear in $\bbeta_d$, $\int_0^T \lambda_d(s)\, ds = \bbeta_d^\top \bc_d$, with the coefficient vector
\begin{equation}
\bc_d = \int_0^T \bx_d(s)\, ds = \Big[\,T,\ \tfrac{G(v_i T + a_i) - G(a_i)}{v_i},\ \textstyle\sum_{k} \tfrac{G(\omega_i (T - t^j_k) + b_i) - G(b_i)}{\omega_i}\,\Big],
\end{equation}
which depends on the data and the hidden layer but not on $\bbeta_d$. Every entry is positive, as the integral of a positive feature.

\paragraph{The exact log-likelihood.} The intensity is the positive part of the predictor, so its integral differs from $\bbeta_d^\top \bc_d$ wherever the predictor is negative. Write $(x)_- = \max(-x, 0)$ for the negative part of a real number, so that $\max(x, 0) = x + (x)_-$. Applying this identity to $x = \lambda_d(s)$ at each time and integrating over the window,
\begin{equation}
\label{eq:split}
\int_0^T \max\big(\lambda_d(s), 0\big)\, ds = \bbeta_d^\top \bc_d + P_d(\bbeta_d), \qquad
P_d(\bbeta_d) = \int_0^T \big(\bbeta_d^\top \bx_d(s)\big)_-\, ds \ \ge 0.
\end{equation}
We call $P_d$ the negative mass of the predictor: the area between $\lambda_d$ and zero where $\lambda_d$ is negative. The log-likelihood \eqref{eq:ll} is $-\infty$ unless the predictor is positive at every event, since no event can occur where the intensity is zero. The feasible set is the set of weights for which the predictor is positive at every event of dimension $d$. Between events the predictor may be negative, which allows inhibitory kernels. On the feasible set $\lambda^*_d(t_n) = \lambda_d(t_n)$ at every event, so \eqref{eq:ll} separates over dimensions, and the exact log-likelihood of dimension $d$ under the link $\max(\lambda, 0)$ is
\begin{equation}
\label{eq:max-objective}
\mathcal{L}^{\max}_d(\bbeta_d) = \sum_{n \,:\, d_n = d} \log\!\big(\bbeta_d^\top \bx_d(t_n)\big) - \bbeta_d^\top \bc_d - P_d(\bbeta_d).
\end{equation}
The $D$ dimensions decouple into $D$ independent maximization problems.

\paragraph{The identity link as a special case.} If the predictor is nonnegative over the whole window, so that $\lambda^*_d = \lambda_d$, the negative mass vanishes and \eqref{eq:max-objective} reduces to
\begin{equation}
\label{eq:objective}
\mathcal{L}_d(\bbeta_d) = \sum_{n \,:\, d_n = d} \log\!\big(\bbeta_d^\top \bx_d(t_n)\big) - \bbeta_d^\top \bc_d
\end{equation}
for dimension $d$. We call \eqref{eq:objective} the identity-link objective, as it is the log-likelihood with the intensity taken to be the predictor itself. It needs no grid, and on the feasible set it is concave, as the logarithm of a linear function is concave and the second term is linear. It is exact when $\lambda_d \ge 0$ throughout, as when the base intensity is positive and every kernel is nonnegative. When the predictor does go below zero, the identity-link objective exceeds the log-likelihood by the negative mass, $\mathcal{L}_d = \mathcal{L}^{\max}_d + P_d$. It therefore rewards negative stretches of the predictor between events, and its maximizer tends to overstate the inhibition. For one event at time zero, a constant base intensity $\mu > 0$ and the kernel $-A e^{-\tau}$ with $A > \mu$, the excess $P(A) = A - \mu - \mu \log(A/\mu)$ grows with the depth $A$ of the inhibition and is convex in it.

\begin{proposition}
\label{prop:concave}
$P_d$ is convex, so $\mathcal{L}^{\max}_d$ is concave on the feasible set. If a maximizer $\hat\bbeta_d$ of the identity-link objective \eqref{eq:objective} has $P_d(\hat\bbeta_d) = 0$, it also maximizes $\mathcal{L}^{\max}_d$. Both statements hold with the same ridge penalty added to the two objectives.
\end{proposition}
\noindent The proof is in Appendix~\ref{app:proofs}.

The concavity in Proposition~\ref{prop:concave} is an instance of a classical fact. For the identity link, \citet{ogata1978} notes that the Hessian of the log-likelihood is nonpositive definite for intensities linear in the parameters. \citet{paninski2004} shows that the log-likelihood is concave for any convex and log-concave link of a predictor linear in the parameters, a class that contains $\max(x, 0)$, and that the predictor may include filters of the process's own past events. \citet{lemonnier2014} maximize the identity-link objective for an exponential basis, on the argument that its maximizers rarely have negative stretches. The second statement of Proposition~\ref{prop:concave} gives the condition, $P_d(\hat\bbeta_d) = 0$, under which this relaxation is exact. It typically holds for excitatory kernels with a positive base, and it can be checked at the fit.

\subsection{Estimation}
\label{sec:estimation}

\paragraph{Quadrature of the negative mass.} The negative mass has no closed form, and it is not twice differentiable: the negative part has a kink at zero, so the Hessian of $P_d$ vanishes almost everywhere and a Newton step would not see its curvature. We therefore smooth the kink with the softplus $\rho_\delta(x) = \delta \log(1 + e^{x/\delta})$, applied to $-x$, and evaluate the integral by the midpoint rule on $M$ cells of width $h$ covering $[0, T]$, with midpoints $u_1, \dots, u_M$,
\begin{equation}
\label{eq:Pdelta}
P_{d,\delta}(\bbeta_d) = h \sum_{r=1}^{M} \rho_\delta\big(-\bbeta_d^\top \bx_d(u_r)\big).
\end{equation}
 By Lemma~\ref{lem:softplus} in Appendix~\ref{app:proofs}, $\rho_\delta$ is smooth and strictly convex and exceeds $\max(x, 0)$ by at most $\delta \log 2$. Each term of \eqref{eq:Pdelta} is therefore a smooth convex function of a linear function of $\bbeta_d$, so $P_{d,\delta}$ is exactly convex: smoothing and discretization change the value of the negative mass but not its convexity. We take $\delta = 0.01\, N_d / T$, one percent of the mean event rate, and by default $h = \bar\tau/(8 p_\varphi)$, an eighth of the narrowest transition width of the basis. The grid covers the whole window, since a time-varying base can make the predictor negative anywhere. Appendix~\ref{app:proofs} gives the error of each approximation.

\paragraph{The penalized objective.} A frozen hidden layer with moderately many units produces collinear kernel features, so the curvature of the log-likelihood is nearly singular and the recovered kernel unstable. A quadratic ridge penalty \citep{hoerl1970} is the standard remedy in the extreme learning machine literature \citep{huang2012}. We penalize the kernel weights only, as location and low-order trend terms are commonly left out of a ridge \citep[Section~3.4.1]{hastie2009}: a ridge on the base would bias a time-varying base intensity towards a constant. The estimate maximizes
\begin{equation}
\label{eq:Fd}
F_d(\bbeta_d) = \sum_{n \,:\, d_n = d} \log \lambda_d(t_n) - \bbeta_d^\top \bc_d - h \sum_{r=1}^{M} \rho_\delta\big(-\lambda_d(u_r)\big) - \tfrac12 \tilde\bbeta_d^\top \Gamma_d\, \tilde\bbeta_d,
\end{equation}
the smoothed log-likelihood $\mathcal{L}_d - P_{d,\delta}$ minus a penalty on the standardized weights $\tilde\bbeta_d$, defined next.

\paragraph{Standardized coordinates.}Let $X_d$ be the $N_d \times q$ design whose rows are the features $\bx_d(t_n)^\top$ at the $N_d$ events of dimension $d$, and $U_d$ the $M \times q$ grid design whose rows are $\bx_d(u_r)^\top$ at the $M$ cell midpoints. The ridge acts on the standardized weights $\tilde\bbeta_d = S\bbeta_d$, with $S$ a positive diagonal $q \times q$ matrix of column scales. The designs and the integrated features become $\tilde X_d = X_d S^{-1}$, $\tilde U_d = U_d S^{-1}$ and $\tilde\bc_d = S^{-1}\bc_d$. This leaves the predictor and the objective unchanged and puts the penalty on comparable scales. A base column $c$ is scaled by its norm $\|X_{d,:c}\|_2$. The kernel column of source $j$ and unit $i$ holds at each event of $d$ the summed response $H_{dj,i}$ of unit $i$ to the earlier events of $j$. It is scaled by $s_{dj,i}$, its expected norm if the events of $j$ were a Poisson process at their mean rate $\bar\lambda_j = N_j/T$. The scale depends on the target $d$ through the length $N_d$ of the column. Unlike the observed norm of the column, which can be nearly zero under strong inhibition, $s_{dj,i}$ is positive for every unit, so the ridge acts on every kernel weight (Appendix~\ref{app:scale}). The penalty is $\Gamma_d = \operatorname{diag}(\gamma_{d,c})$ over the columns $c$, with \begin{equation}
\label{eq:Gamma}
\gamma_{d,c} = \big(\varepsilon_0 + \gamma_d\,\Ind[\,c \in \text{kernel block}\,]\big)/\bar\lambda_d^2,
\end{equation} where $\varepsilon_0 = 10^{-8}$ is a negligible jitter that keeps the Newton system positive definite, so the base weights are effectively unpenalized, and $\gamma_d$ is the kernel ridge. Dividing by $\bar\lambda_d^2$ expresses the penalty with time measured in mean inter-event times, the scale of the log-likelihood curvature.

\paragraph{Newton step.} With $\lambda = \tilde X_d \tilde\bbeta_d$ and $\nu = \tilde U_d \tilde\bbeta_d$ the predictor at the events and on the grid, and $\zeta = \sigma(-\nu/\delta)$ elementwise, where $\sigma(x) = 1/(1 + e^{-x})$ is the logistic function, the gradient and the negative Hessian of the smoothed log-likelihood in standardized coordinates are
\begin{equation}
\label{eq:gradient}
\tilde g_d = \tilde X_d^\top (1 \oslash \lambda) - \tilde\bc_d + h\, \tilde U_d^\top \zeta, \qquad
J_d = \tilde X_d^\top W_X \tilde X_d + \tilde U_d^\top W_U \tilde U_d,
\end{equation}
with $W_X = \operatorname{diag}(1 \oslash \lambda^2)$, $W_U = \tfrac{h}{\delta} \operatorname{diag}\big(\zeta \odot (1 - \zeta)\big)$, and $\oslash$ and $\odot$ elementwise division and multiplication (Appendix~\ref{app:proofs}). $J_d$ is the observed information of the smoothed log-likelihood. Both weights are nonnegative, so $J_d$ is positive semidefinite, and the grid weights are nonzero only within a few $\delta$ of a zero crossing of the predictor. The Newton step solves
\begin{equation}
\label{eq:penalized}
\big(J_d + \Gamma_d\big)\,\tilde\Delta = \tilde g_d - \Gamma_d\, \tilde\bbeta_d,
\end{equation}
the penalized iteratively reweighted least squares update of an identity-link Poisson regression with the grid points as a second block of observations \citep{wood2017}. For the identity-link objective the grid block is absent. Its maximizer is the penalized maximum likelihood estimate. We take the step $\tilde\bbeta_d \leftarrow \tilde\bbeta_d + \varsigma \tilde\Delta$, halving $\varsigma$ from one until the predictor is positive at every event and $F_d$ does not decrease. Both conditions hold for small $\varsigma$, since the feasible set is open and $J_d + \Gamma_d$ is positive definite, so $\tilde\Delta$ is an ascent direction. The iteration stops when $\bar\lambda_d \|\tilde g_d - \Gamma_d \tilde\bbeta_d\| < \mathrm{tol}$. The gradient has the unit of time, so the factor $\bar\lambda_d$, a rate, makes the rule the same in every time unit. Since $\Gamma_d \succ 0$, $F_d$ is strictly concave and has a unique maximizer, so the result does not depend on the start, and we start from the constant intensity $N_d/T$. Algorithm~\ref{alg:fit} summarizes the fit.

\paragraph{Choice of the ridge.} We set $\gamma_d = \max(1/N_d, \gamma_{\text{edf}})$, where $\gamma_{\text{edf}}$ fixes the effective degrees of freedom of the kernel block. With $\xi_i$ the eigenvalues of the standardized kernel Gram matrix, the ridge shrinks direction $i$ by the factor $\xi_i/(\xi_i + \gamma)$, so the effective number of basis functions is
\begin{equation}
\label{eq:edf}
\operatorname{edf}(\gamma) = \sum_i \frac{\xi_i}{\xi_i + \gamma},
\end{equation}
and $\gamma_{\text{edf}}$ solves $\operatorname{edf}(\gamma) = D\,m^\star$ over the kernel blocks of all $D$ sources when that target is below the number of kernel columns. Otherwise only the floor applies. With the default $p_\varphi = 12$ units and $m^\star = 16$ the target is out of reach, so $\gamma_d = 1/N_d$ in every experiment of Section~\ref{sec:experiments} that uses the default. The target takes effect with more units (Sections~\ref{sec:sensitivity} and~\ref{sec:calibration}). {The floor alone is enough for the point estimates and for the intervals of the branching ratios. It is less suited to the pointwise bands of Section~\ref{sec:se}. With $12$ units the fitted kernel cannot follow the true kernel closely, and as the window grows the bands narrow around this approximation and cover the true kernel less often. When bands for the kernel are wanted, we suggest at least $40$ units. The target of $16$ effective degrees of freedom can then be reached, so the ridge keeps the fit to about $16$ effective degrees of freedom while the extra units let the kernel follow the truth more closely. Section~\ref{sec:calibration} shows that the bands then cover the smooth true kernels at close to the nominal rate.} The floor is in the spirit of a unit-information prior \citep{kass1995}, as a diagonal analogue on the standardized kernel block. A unit-information prior carries as much information as one observation, so it guides the estimate only where the data say little. A standardized kernel column carries about $1/\bar\lambda_d^2$ of log-likelihood information spread over $N_d$ events, so $\gamma_d = 1/N_d$ gives each standardized kernel weight the information of one event. It keeps the penalty positive definite on the kernel block whatever the data, so the maximizer is unique even in directions the events do not inform. These include the lags at which strong inhibition holds the rate at zero after every event, where the ridge rather than the likelihood sets the kernel. Since the standardized curvature is close to $\tilde X_d^\top \tilde X_d/\bar\lambda_d^2$, \eqref{eq:edf} is approximately the effective degrees of freedom of the fit. Fixing it rather than the raw feature count keeps the complexity comparable as $p_\varphi$ varies \citep[Section~3.4.1]{hastie2009}. As the design becomes collinear, $\gamma_{\text{edf}}$ rises and suppresses its near-null directions, which a fixed ridge would not.

\paragraph{Time units.}The estimate does not depend on the unit of time. If every event time, the window and the horizon $\bar\tau$ are multiplied by $\vartheta > 0$, the default $h$ follows $\bar\tau$, the branching matrix is unchanged, and each kernel $\varphi_{dj}(\tau)$ becomes $\varphi_{dj}(\tau/\vartheta)/\vartheta$ (Appendix~\ref{app:scale}).

\begin{algorithm}[t]
\caption{Fit of dimension $d$. The identity link leaves out $U_d$; the active grid (Algorithm~\ref{alg:active}) keeps only some of its rows.}
\label{alg:fit}
\begin{algorithmic}[1]
\Require events on $[0, T)$, lag horizon $\bar\tau$, numbers of units $p_\mu$ and $p_\varphi$, target $m^\star$, tolerance $\mathrm{tol}$
\State draw the hidden weights $\{v_i, a_i\}$ and $\{\omega_i, b_i\}$ once (Section~\ref{sec:features})
\State build $X_d$ at the events, $\bc_d$, and $U_d$ at the cell midpoints; $\delta \gets 0.01\,N_d/T$, $h \gets \bar\tau/(8p_\varphi)$
\State scale the columns: $\tilde X_d \gets X_d S^{-1}$, $\tilde U_d \gets U_d S^{-1}$, $\tilde\bc_d \gets S^{-1}\bc_d$ (Section~\ref{sec:estimation})
\State $\gamma_d \gets \max(1/N_d, \gamma_{\text{edf}})$ with $\operatorname{edf}(\gamma_{\text{edf}}) = m^\star$ \eqref{eq:edf}, and $\Gamma_d$ from \eqref{eq:Gamma}
\State $\tilde\bbeta_d \gets S\,(N_d/T, 0, \dots, 0)^\top$ \Comment{constant intensity}
\Repeat
  \State $\lambda \gets \tilde X_d\tilde\bbeta_d$, $\nu \gets \tilde U_d\tilde\bbeta_d$ \Comment{predictor at events and cells}
  \State $g \gets \tilde g_d - \Gamma_d\tilde\bbeta_d$, with $\tilde g_d$ and $J_d$ from \eqref{eq:gradient}
  \State $\tilde\Delta \gets (J_d + \Gamma_d)^{-1} g$ \Comment{Newton step \eqref{eq:penalized}}
  \State $\varsigma \gets 1$; halve $\varsigma$ while $\min \tilde X_d(\tilde\bbeta_d + \varsigma\tilde\Delta) \le 0$ or $F_d(\tilde\bbeta_d + \varsigma\tilde\Delta) < F_d(\tilde\bbeta_d)$
  \State $\tilde\bbeta_d \gets \tilde\bbeta_d + \varsigma\tilde\Delta$
\Until{$\bar\lambda_d \|g\| < \mathrm{tol}$}
\State \Return $\bbeta_d = S^{-1}\tilde\bbeta_d$
\end{algorithmic}
\end{algorithm}

\subsection{The active grid and the cost of a fit}
\label{sec:active}

Building the grid design $U_d$, one row for each of the $M = T/h$ cells of width $h$ of Section~\ref{sec:estimation}, and using all its rows in every Newton step is most of the cost of the fit, yet in a cell where the predictor is at least $20\delta$ the smoothed negative mass and its derivatives are below $e^{-20} \approx 2 \times 10^{-9}$ of their scale. We therefore build rows only for the cells where the predictor may be below $20\delta$. To find these cells without building every row, we approximate the predictor on the whole grid. Each kernel is interpolated linearly between its values at multiples of $h$, which turns its sum over past events into a convolution that a fast Fourier transform computes for all cells at once. Lemma~\ref{lem:interp} in Appendix~\ref{app:active} bounds the error of the interpolation and of the truncation of the history sums, which gives a lower bound on the predictor in each cell. The selection starts at the identity-link estimate, which needs no grid. When the predictor stays well above zero, no cell is selected and that estimate is the result. Otherwise we fit on the selected cells, select again at the new estimate, and repeat until no cell is added. A last check bounds how much the cells left out could change the gradient. If this bound exceeds the stopping tolerance, the fit uses the full grid. Otherwise the gradient of the full-grid objective is at most twice the tolerance (Proposition~\ref{prop:active}). Algorithm~\ref{alg:active} in Appendix~\ref{app:active} gives the steps. Section~\ref{sec:linkcost} gives the share of the cells selected, the agreement with the full grid and the gain in time. Grids of fewer than $20{,}000$ cells are used in full.

\paragraph{Computational cost.} A dense history sum costs $O(N^2 p)$ time for $N$ events and $p$ units, and the truncation at $\tau_{\max}$ of Section~\ref{sec:features} reduces it to $O(Np)$ at a fixed event rate. The full grid design adds $O(Np\, \tau_{\max}/h)$. A Newton step costs $O\big((N_d + M) q + (N_d + M_0) q^2 + q^3\big)$, with $q$ the number of output weights. The first part is the predictor and the gradient on all rows. The second is the curvature $J_d$, from the event rows and the $M_0$ cells whose predictor is within $40\delta$ of zero, since the other cells have a negligible curvature. The third is the solution of the $q \times q$ system. On the active grid the number $|A|$ of selected cells replaces $M$. Selecting them takes, per target dimension, $O(D M \log K)$ operations for the convolutions, with $K$ the number of lags in a kernel table, and $O(M p_\mu)$ for the base network (Appendix~\ref{app:active}). This is done once at the identity-link estimate and once after each selection round. Since the objective is concave, the fit needs no learning rate or epochs.

\subsection{Branching ratio and stability}
\label{sec:branching}

With the decaying basis each kernel is integrable and its integral, the branching ratio from dimension $j$ into dimension $d$, is available in closed form,
\begin{equation}
\eta_{dj} = \int_0^\infty \varphi_{dj}(\tau)\, d\tau = \sum_{i=1}^{p_\varphi} w_{dj,i}\, \frac{G(b_i)}{|\omega_i|},
\end{equation}
which follows from \eqref{eq:kernel} and \eqref{eq:G}. For nonnegative kernels the matrix $\eta = [\eta_{dj}]$ describes the average number of direct offspring events across dimensions. For nonnegative kernels a spectral radius of $\eta$ below one indicates a stable and stationary process. With signed kernels and the link $\max(\lambda, 0)$, the sufficient condition of \citet{bremaud1996} uses the integrated absolute kernels $\int_0^\infty |\varphi_{dj}(\tau)|\, d\tau$ in place of $\eta_{dj}$.

\subsection{Standard errors and bands}
\label{sec:se}

The kernel values and the branching ratios are linear in the output weights. The kernel value $\varphi_{dj}(\tau)$ is $\bbeta_d^\top \mathbf{a}_j(\tau)$, where $\mathbf{a}_j(\tau)$ holds $\Phi(\omega_i \tau + b_i)$ in the block of source $j$ and zeros elsewhere, and the branching ratio $\eta_{dj}$ is $\bbeta_d^\top \mathbf{q}_j$, with $G(b_i)/|\omega_i|$ in the same block. If $V_d$ is the covariance matrix of the weight vector $\hat\bbeta_d$, the variance of one such quantity $\boldsymbol{\ell}^\top \hat\bbeta_d$ is $\boldsymbol{\ell}^\top V_d\, \boldsymbol{\ell}$, so its standard error is $(\boldsymbol{\ell}^\top V_d\, \boldsymbol{\ell})^{1/2}$, with no delta method. We take
\begin{equation}
\label{eq:cov}
V_d = S^{-1}\big(J_d + \Gamma_d\big)^{-1} S^{-1},
\end{equation}
the inverse of the matrix of the Newton system \eqref{eq:penalized} at the estimate, so the solver has already formed it and the fit keeps it. The factors $S^{-1}$ map it back from the standardized weights $\tilde\bbeta_d = S\bbeta_d$ to the original ones. Reading the ridge as a Gaussian prior on the standardized kernel weights, $V_d$ is the covariance of the Laplace approximation to the posterior. Our fit has the structure of a penalized regression spline, a weighted sum of fixed basis functions with a quadratic penalty, and \eqref{eq:cov} is the covariance used for intervals in that setting \citep[eq.~(2)]{marra2012}. On the active grid, \eqref{eq:cov} leaves out the cells far from zero, which changes it by a negligible amount (Appendix~\ref{app:active}).

For a stationary excitatory process with a constant base intensity whose kernels lie in the span of the features, the unpenalized estimate is asymptotically normal with the inverse Fisher information as its covariance \citep[Theorem~5]{ogata1978}. Then $\hat\eta \pm 1.96\, \widehat{\mathrm{se}}$ is an asymptotic $95\%$ interval. The theorem assumes an intensity that is strictly positive for every parameter value \citep[assumption (B2)]{ogata1978}. Under the max link this holds near a truth with a positive base and positive kernel weights: there every kernel is nonnegative and the predictor stays positive. It fails under inhibition, where the intensity can reach zero. Asymptotic normality there is an open question even for exponential kernels \citep[Section~3.5.2]{bonnet2022}.

Our fits also differ from the setting of the theorem under excitation. The kernels of Section~\ref{sec:calibration} do not lie in the span of the features, and we have not checked the technical conditions~C of the theorem for the probit features. The fit also has a ridge. We therefore check the intervals by simulation in Section~\ref{sec:calibration}.

The pointwise band $\hat\varphi_{dj}(\tau) \pm 1.96\, \widehat{\mathrm{se}}(\tau)$ from \eqref{eq:cov} describes the sampling variability of the estimate within the span of the frozen features, conditional on the draw of the hidden layer. It does not include the error of approximating the true kernel within that span. That error does not shrink as $T$ grows while the band does, so it is a band for the kernel within the span and not a confidence band for the true kernel.

\section{Numerical experiments}
\label{sec:experiments}

We follow the experimental design of \citet{joseph2023}. We reproduce its simulated experiments with the max and the identity links and add a power law kernel, but not its experiment with a sigmoid link or its applications to real data. We first recover time-varying base intensities with no excitation, then a range of univariate kernels, then bivariate processes with mixed excitation and inhibition, and we benchmark the univariate kernels against the \texttt{tick} library. Tables~\ref{tab:nhpp} and~\ref{tab:uni} report differences of negative log-likelihoods, and Tables~\ref{tab:tick} and~\ref{tab:biv} and Figure~\ref{fig:sensitivity} the held-out negative log-likelihood per event in excess of that of the true process; in both, smaller is better. {Table~\ref{tab:cost} compares the fit time and kernel error of the two links, and Table~\ref{tab:coverage} checks the coverage of the intervals and bands.} All fits are timed on a laptop, and Table~\ref{tab:cost} collects the fit times of the two links in one place. Table~\ref{tab:dgp} in the appendix lists every simulated process and its simulator. The univariate processes are simulated by thinning \citep{ogata1981}, mostly with the reference code of \citet{joseph2023}. The bivariate processes are simulated by thinning of the per-dimension rates $\max(\lambda_d, 0)$ of \eqref{eq:intensity}, which the bivariate simulator of the reference code does not reproduce when a predictor is negative. Each simulator is checked against the intensity of its design with the time-rescaling theorem \citep{brown2002}, and none is rejected. All kernels use the decaying probit basis of Section~\ref{sec:features} with the defaults of $p_\varphi = 12$ units and a target of $m^\star = 16$ effective degrees of freedom. Unless stated otherwise the estimator maximizes the exact log-likelihood on the active grid of Section~\ref{sec:active}, with the defaults of Section~\ref{sec:estimation}. {In this section we call this estimator ELM, max link, and the same estimator maximizing the identity-link objective of Section~\ref{sec:concave}, which leaves out the negative mass and needs no grid, ELM, identity link. Both use the same features, ridge and solver. In the text we shorten them to the max link and the identity link.} 

\subsection{Time-varying base intensity}
\label{sec:nhpp}

\begin{figure}[htbp]
\centering
\includegraphics[width=0.9\linewidth]{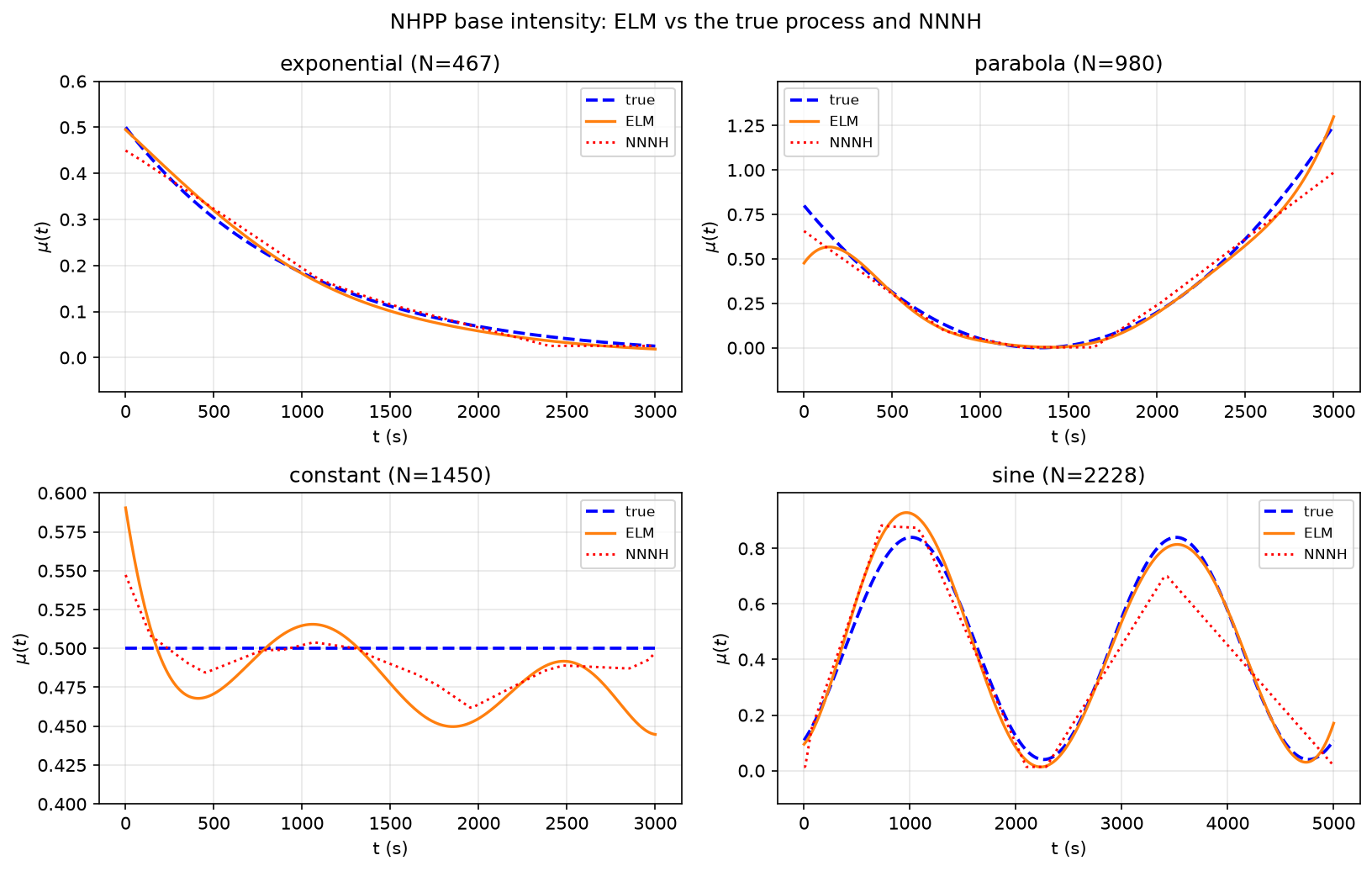}
\caption{Base intensity recovery: true intensity (blue), NNNH (red) and probit ELM (orange).}
\label{fig:nhpp}
\end{figure}

We simulate an inhomogeneous Poisson process with four base intensity shapes, exponential, parabolic, constant and sinusoidal. We fit the base network alone, that is the estimator of Section~\ref{sec:method} without kernels, with $p_\mu = 20$ base units ($3$ for the exponential shape), no ridge and the full grid of step $0.05$. Table \ref{tab:nhpp} compares the estimator to the reference NNNH network, trained by stochastic gradient descent, over $S = 25$ independent simulations. Its columns $\Delta_{\text{true}}$ and $\Delta_{\text{NNNH}}$ are the ELM negative log-likelihood minus that of the true parameters and of NNNH on the same sample, so a negative value favors the ELM. NNNH is refit on the first five simulations only, so $\Delta_{\text{NNNH}}$ and its time are over those five. Both times are medians. The probit ELM reaches at least the in-sample log-likelihood of the true intensity on all four shapes. It matches or improves on NNNH, by a median of $34$ {nats} on the sine shape, in $360$ to $1200$ times less time (Table~\ref{tab:nhpp}). Figure \ref{fig:nhpp} shows that the recovered intensities track the truth. The \texttt{tick} learners use a constant base rate, which cannot follow these shapes. The parabolic base intensity approaches zero, and there the link matters even without a kernel. The identity-link objective lets the fitted base intensity dip below zero away from the events and is worse than the max link by a median of $0.5$ {nats}, with a ninetieth percentile of $3.6$. On the other three shapes the two objectives agree, and the identity-link fit takes a few milliseconds.
\begin{table}[htbp]
\centering
\caption[Base intensity recovery]{Base intensity recovery over $S$ simulations. $\bar N$ is the mean number of events. $\Delta_{\text{true}}$ and $\Delta_{\text{NNNH}}$ are the ELM negative log-likelihood minus that of the true intensity and of NNNH on the same sample, in nats over the whole sample, given as median [10th, 90th percentile]; a negative value favours the ELM. NNNH is refit on the first five simulations only, so $\Delta_{\text{NNNH}}$ and its time are over those five. Times are medians.}
\label{tab:nhpp}
\vspace{8pt}
\begin{tabular}{lrrrrrr}
\toprule
shape & $\bar N$ & $S$ & $\Delta_{\text{true}}$ & $\Delta_{\text{NNNH}}$ & ELM time (s) & NNNH time (s) \\
\midrule
exponential & 476 & 25 & $-2\ [-3, -1]$ & $0\ [-1, +1]$ & $0.017$ & $8.7$ \\
parabola & 1041 & 25 & $-5\ [-7, -3]$ & $-3\ [-7, 0]$ & $0.054$ & $19.5$ \\
constant & 1506 & 25 & $-4\ [-8, -2]$ & $0\ [-2, 0]$ & $0.027$ & $28.7$ \\
sine & 2205 & 25 & $-3\ [-4, 0]$ & $-34\ [-104, -10]$ & $0.089$ & $106.1$ \\
\bottomrule
\end{tabular}
\end{table}

\subsection{Univariate kernels}
\label{sec:univariate}

\begin{figure}[htbp]
\centering
\textbf{(a)}\par\smallskip
\includegraphics[width=\linewidth]{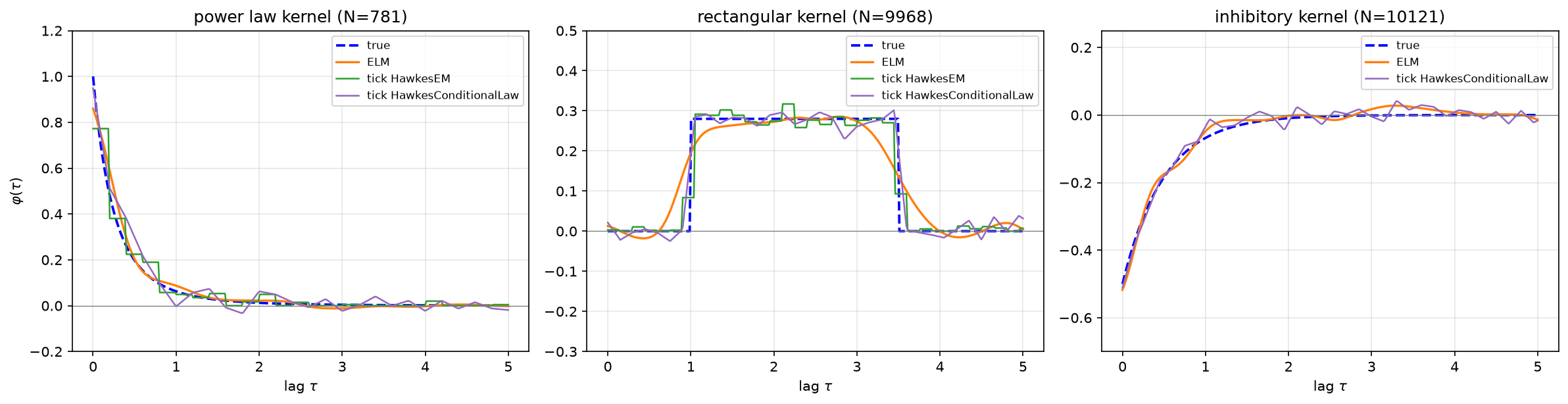}
\par\medskip\textbf{(b)}\par\smallskip
\includegraphics[width=0.68\linewidth]{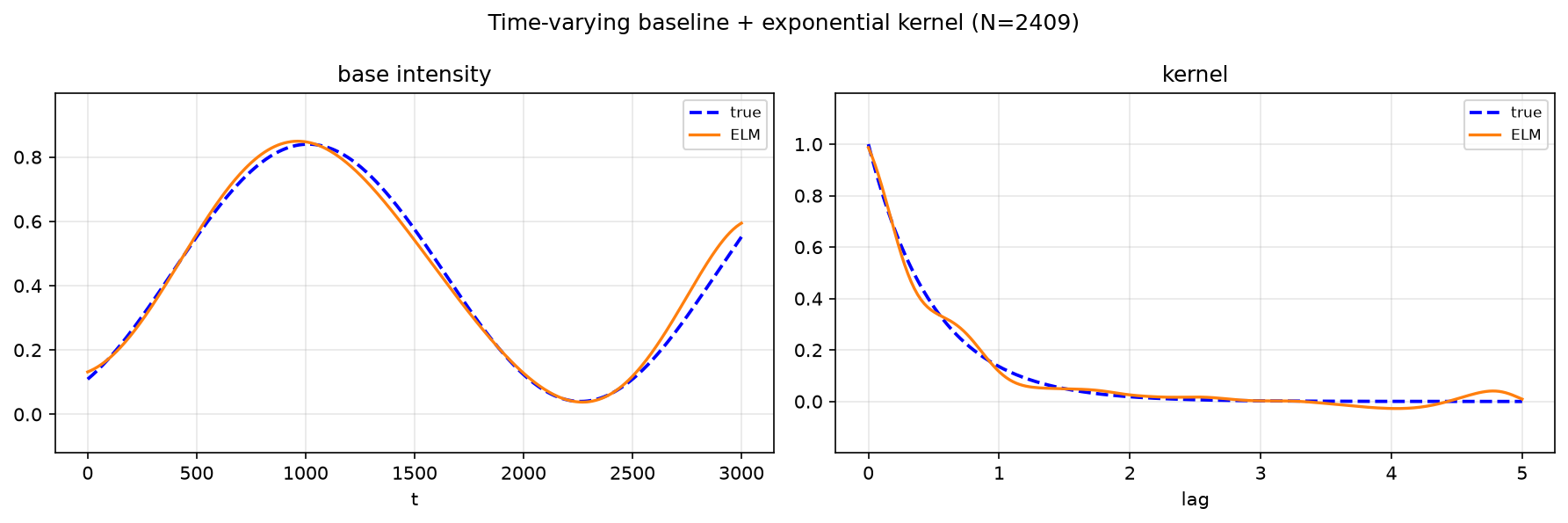}
\caption{Univariate fits. (a) Power law, rectangular and inhibitory kernels: true (blue), probit ELM (orange), \texttt{tick} \texttt{HawkesEM} (green) and \texttt{HawkesConditionalLaw} (purple). (b) The sine-base process: base intensity (left) and exponential kernel (right), true (blue) and probit ELM (orange).}
\label{fig:uni}
\end{figure}

We next fit self-exciting processes with a constant base intensity and a single kernel. Table \ref{tab:uni} collects the results. The kernel RMSE is the root mean square of the fitted minus the true kernel over equally spaced lags. Both log-likelihoods are evaluated by the same rule, the exact event term and a quadrature of the compensator of $\max(\lambda, 0)$. A negative $\Delta_{\text{true}}$ means the ELM reaches at least the likelihood of the true parameters; the positive value for the box kernel is the residual a smooth basis leaves at a discontinuity. The power law kernel $\varphi(\tau) = (1+\tau)^{-4}$ is a smooth decaying shape. Figure~\ref{fig:uni}(a) overlays the true and fitted kernels, and the ELM kernel agrees closely with the truth. The rectangular kernel, $\varphi(\tau) = 0.28$ on $(1, 3.5)$ with $\eta = 0.7$, is discontinuous. The inhibitory kernel $\varphi(\tau) = -0.5 e^{-2\tau}$ takes negative values, and its process is simulated under the $\max$ link. The estimator recovers the box and the inhibitory decay, as shown in Figure~\ref{fig:uni}(a), with the mild ripple that a smooth basis produces near a discontinuity. The inhibitory panel shows \texttt{HawkesConditionalLaw} only: on that sample \texttt{HawkesEM}, \texttt{HawkesSumExpKern} and \texttt{HawkesBasisKernels} return kernels of absolute value at most $0.06$, against a true kernel that starts at $-0.5$. The last row, a sinusoidal base with an exponential kernel and $p_\mu = 15$ base units, checks the separation of Section~\ref{sec:features}: the base network recovers the periodic base while the kernel is fitted jointly (Figure~\ref{fig:uni}(b)).

Refitting the power law with a logistic activation and its softplus integral gives a negative log-likelihood of $2342.1$ against $2343.2$ for the probit, so the accuracy is not specific to the probit. 

\begin{table}[htbp]
\centering
\caption[Univariate kernels]{Univariate kernels over $S$ simulations of length $T$, median [10th, 90th percentile]. Kernel RMSE: root mean square of the fitted minus the true kernel over equally spaced lags. $\Delta_{\text{true}}$: ELM negative log-likelihood minus that of the true parameters on the same sample, in nats over the whole sample, both with the compensator of $\max(\lambda, 0)$; a negative value means the ELM reaches at least the likelihood of the truth. Fit times are in Table~\ref{tab:cost}.}
\label{tab:uni}
\vspace{8pt}

\begin{tabular}{lrrrr}
\toprule
kernel & $T$ & $S$ & kernel RMSE & $\Delta_{\text{true}}$ \\
\midrule
power law & 10000 & 30 & $0.025\ [0.021, 0.032]$ & $-6\ [-9, -3]$ \\
rectangular & 60000 & 8 & $0.046\ [0.046, 0.047]$ & $+184\ [+164, +196]$ \\
inhibitory & 14000 & 8 & $0.013\ [0.011, 0.014]$ & $-4\ [-6, 0]$ \\
sine base & 3000 & 25 & $0.025\ [0.021, 0.030]$ & $-10\ [-15, -6]$ \\
\bottomrule
\end{tabular}

\end{table}

\subsection{Comparison with the tick library}
\label{sec:tick}

We now benchmark the univariate kernels against \texttt{tick} \citep{bacry2018tick}, a specialized Hawkes library whose estimators are common baselines. We score every learner out of sample, since an in-sample log-likelihood would favor the least regularized fit. Each learner is fit on the first seventy percent of the window and scored by the log-likelihood per event of the held-out remainder under $\max(\lambda, 0)$, conditioning on the full history. The true process is scored by the same rule (details in Appendix~\ref{app:tables}). Table~\ref{tab:tick} reports the true process's score minus each learner's, the excess negative log-likelihood, so zero is the best possible.

\begin{figure}[htbp]
\centering
\includegraphics[width=\linewidth]{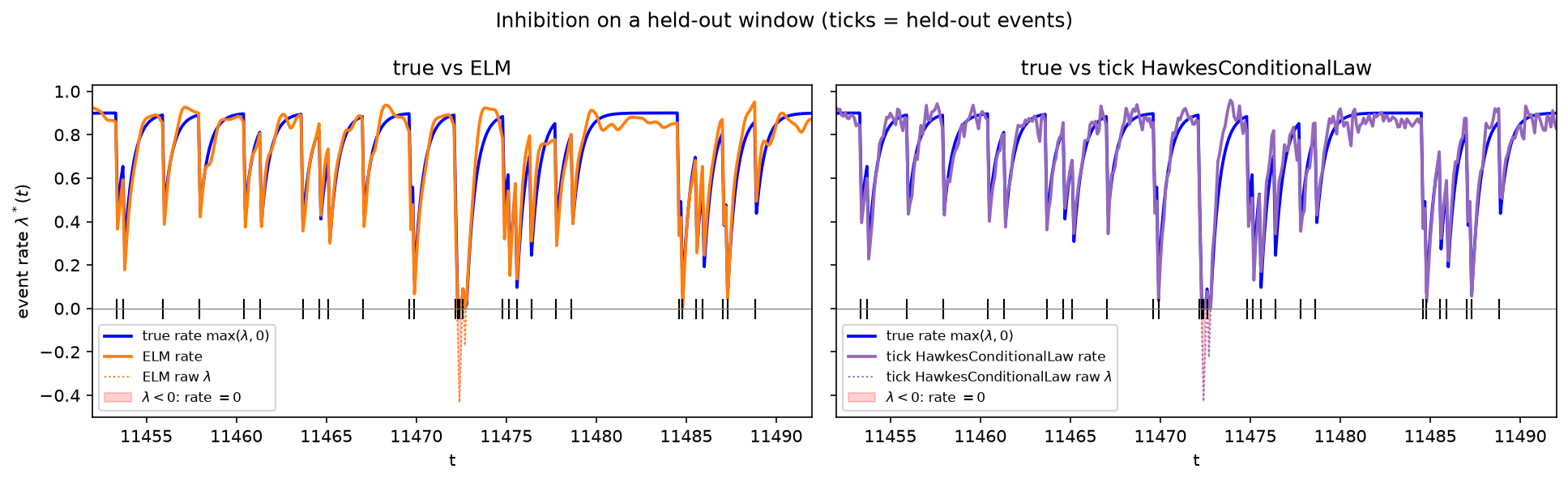}
\caption{Intensity on a held-out window of the inhibitory process, with held-out events as ticks: true rate (blue), and the rate (solid) and linear predictor $\lambda$ (dotted) of the probit ELM (left) and of \texttt{HawkesConditionalLaw} (right).}
\label{fig:inhiblambda}
\end{figure}

Table \ref{tab:tick} compares the estimator with the true process and four \texttt{tick} estimators: the nonparametric \texttt{HawkesEM} \citep{lewis2011}, the parametric \texttt{HawkesSumExpKern}, the basis method \texttt{HawkesBasisKernels} \citep{zhou2013}, and \texttt{HawkesConditionalLaw} \citep{bacry2014}, the only one that admits signed kernels. We use \texttt{tick} 0.8.0.2 with the settings of Table~\ref{tab:ticksettings} in the appendix. Each process is simulated $200$ times, and every learner is fit to the same realizations. To compare two learners we subtract their scores on each realization and average over the realizations. Such differences are given in brackets below, in $10^{-3}$ nats per event with their standard errors. A positive difference favours the ELM. \texttt{HawkesEM} and \texttt{HawkesBasisKernels} start from random values, which we seed by realization. \texttt{HawkesBasisKernels} returns non-finite estimates on every power law realization and on $11$ of the inhibitory ones. On the power law the estimator scores above \texttt{HawkesEM} on $153$ of the $200$ realizations ($14.1 \pm 1.7$) and above \texttt{HawkesConditionalLaw} on $187$ ($48.2 \pm 2.7$). The parametric \texttt{HawkesSumExpKern}, given three fixed decays, scores slightly higher on this smooth kernel ($-4.4 \pm 1.4$) and far lower on the box. It fits fastest of all, as sums of exponentials with fixed decays can be updated recursively from one event to the next. On the rectangular kernel the three learners that estimate the kernel on a grid of lags score higher, as the smooth basis cannot follow the jumps of the box exactly (Figure~\ref{fig:uni}(a)): \texttt{HawkesEM} and \texttt{HawkesBasisKernels} lead on every realization ($-9.5 \pm 0.2$ and $-9.7 \pm 0.2$), and \texttt{HawkesConditionalLaw} by less ($-3.6 \pm 0.4$). On the inhibitory kernel the three nonnegative learners fall far behind, and the estimator scores above \texttt{HawkesConditionalLaw} on $172$ of the $200$ realizations ($1.6 \pm 0.1$). The identity-link objective matches the max link on the rectangular kernel and scores slightly lower on the power law ($2.8 \pm 0.4$), whose low base rate lets a small negative ripple of the fitted kernel push its predictor below zero. It is faster than every nonparametric learner, and on the inhibitory kernel the max link is faster than \texttt{HawkesConditionalLaw}, the only learner here that can represent it. Figure~\ref{fig:inhiblambda} shows the inhibitory case at the intensity level: the ELM and \texttt{HawkesConditionalLaw} rates both follow the dips of the true rate $\max(\lambda, 0)$ after each event.

\begin{table}[htbp]
\centering
\caption[Held-out comparison with tick]{Held-out comparison with \texttt{tick}, $200$ realizations per kernel. Each learner is fit on the first $70\%$ of the window. Upper block: negative log-likelihood per event on the held-out $30\%$ minus that of the true process, under $\max(\lambda, 0)$ (Section~\ref{sec:tick}), in $10^{-3}$ nats, mean $\pm$ standard error over the realizations; zero is the best possible. ELM, identity link is the same estimator without the negative mass (Section~\ref{sec:experiments}). n/a: \texttt{HawkesBasisKernels} returned non-finite estimates on every power law realization. Lower block: median fit time on the training window.}
\label{tab:tick}
\vspace{8pt}
\resizebox{\textwidth}{!}{%
\begin{tabular}{lrrrrrr}
\toprule
kernel & {ELM, max link} & {ELM, identity link} & \texttt{HawkesEM} & \texttt{HawkesSumExpKern} & \texttt{HawkesBasisKernels} & \texttt{HawkesConditionalLaw} \\
\midrule\multicolumn{7}{l}{negative log-likelihood per event minus that of the true process} \\
power law & $15.4 \pm 1.3$ & $18.2 \pm 1.6$ & $29.5 \pm 1.4$ & $11.0 \pm 0.7$ & n/a & $63.6 \pm 2.9$ \\
rectangular & $17.6 \pm 0.2$ & $17.6 \pm 0.2$ & $8.1 \pm 0.2$ & $150.2 \pm 0.6$ & $7.9 \pm 0.2$ & $14.0 \pm 0.4$ \\
inhibitory & $1.3 \pm 0.1$ & $1.4 \pm 0.1$ & $42.5 \pm 0.3$ & $41.4 \pm 0.3$ & $41.5 \pm 0.3$ & $2.9 \pm 0.1$ \\
\midrule\multicolumn{7}{l}{median fit time (ms)} \\
power law & $10.2$ & $3.0$ & $7.0$ & $4.2$ & n/a & $48.3$ \\
rectangular & $111.6$ & $23.2$ & $91.1$ & $4.2$ & $157.4$ & $49.3$ \\
inhibitory & $43.0$ & $22.4$ & $94.0$ & $3.8$ & $164.5$ & $49.1$ \\
\bottomrule
\end{tabular}%
}
\end{table}

\subsection{Hyperparameter sensitivity}
\label{sec:sensitivity}

Besides the lag horizon, the estimator has two hyperparameters, the number of hidden units $p$ per kernel and the effective degrees of freedom target $m^\star$ of \eqref{eq:edf}, by default $12$ and $16$. Appendix~\ref{app:tables} varies both jointly on three univariate processes, scoring the $49$ settings by the held-out rule of Section~\ref{sec:tick} (Figure~\ref{fig:sensitivity}). The default lies on a broad plateau, $p \ge 12$ and $m^\star \in \{16, 32\}$, within $0.003$ nats per event of the best setting for every process. Smaller values underfit, and much larger ones overfit mildly.

\subsection{Multivariate processes}
\label{sec:multivariate}

\begin{figure}[htbp]
\centering
\textbf{(a) self-inhibiting process}\par\smallskip
\includegraphics[width=0.72\linewidth]{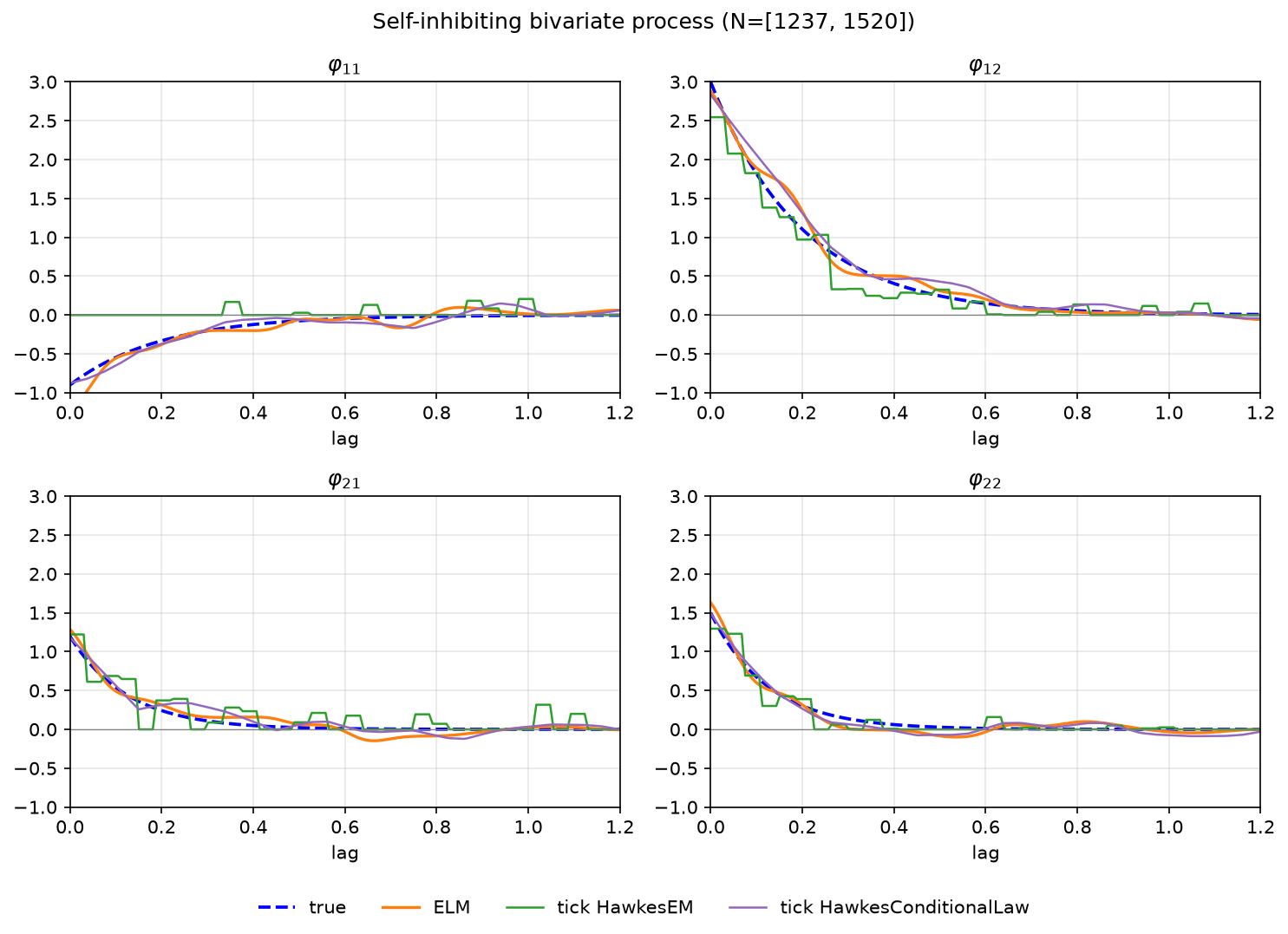}
\par\medskip\textbf{(b) mixed process}\par\smallskip
\includegraphics[width=0.72\linewidth]{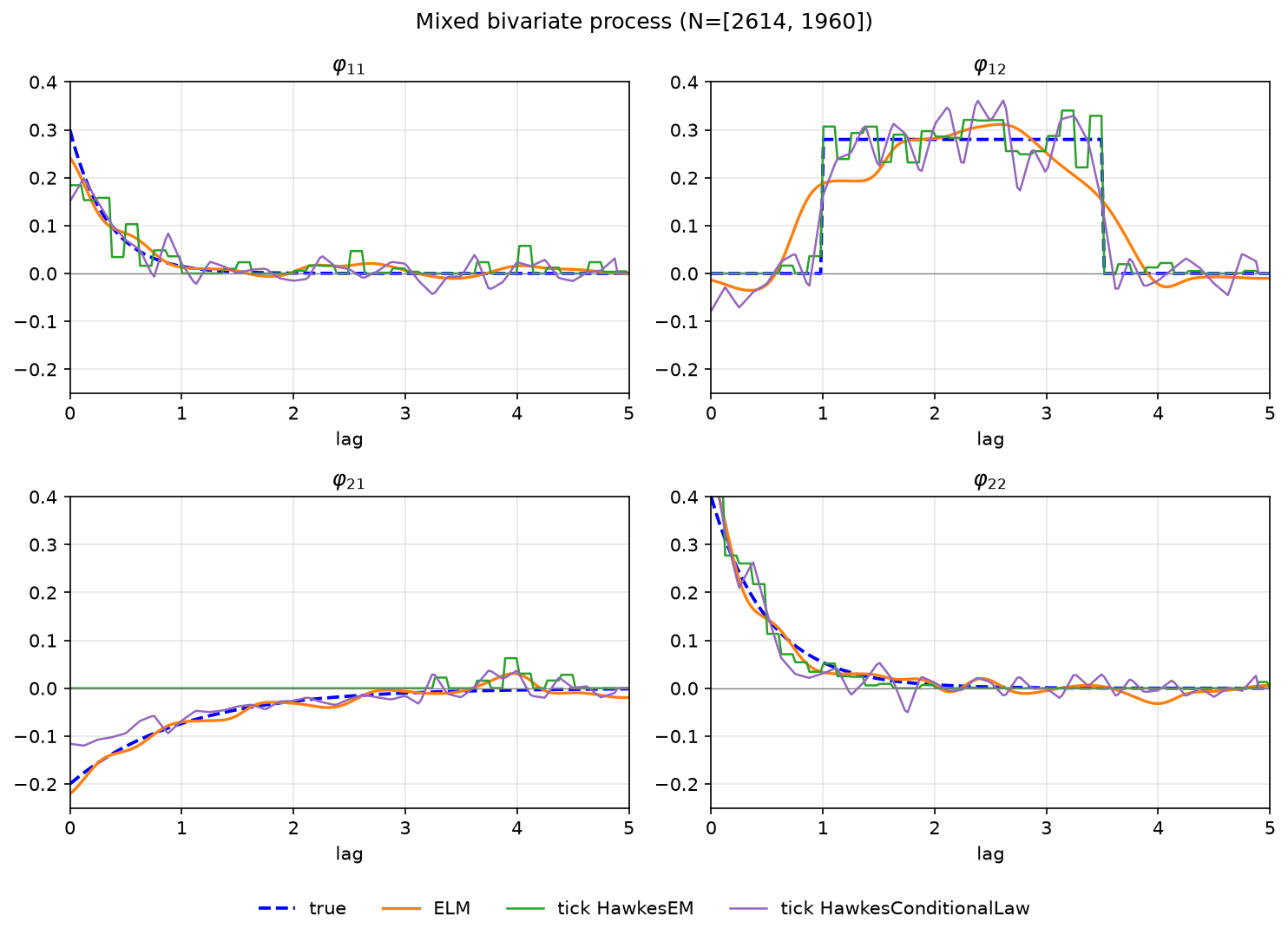}
\caption{Bivariate fits on one realization. The panel in row $d$ and column $j$ shows $\varphi_{dj}$: true (blue), probit ELM (orange), \texttt{tick} \texttt{HawkesEM} (green) and \texttt{HawkesConditionalLaw} (purple).}
\label{fig:biv}
\end{figure}

We simulate the two bivariate processes of \citet{joseph2023} (Table~\ref{tab:dgp}), without refitting NNNH on them. The self-inhibiting process has strong self-inhibition in its first dimension, $-0.9\, e^{-5\tau}$ against a base rate of $0.5$, and excitatory kernels elsewhere. There the true predictor is below zero about $3\%$ of the time (Table~\ref{tab:cost}). The mixed process combines an exponential kernel, a box, and an inhibitory exponential $-0.2\, e^{-\tau}$ from the first dimension into the second. Figure~\ref{fig:biv} shows the fitted kernels on one realization. Table~\ref{tab:biv} compares the learners over $20$ realizations of each process, fitted on the first seventy percent and scored per dimension on the rest by the rule of Section~\ref{sec:tick}.

In the dimensions with inhibition, the first of the self-inhibiting process and the second of the mixed one, the max link scores above every other learner. It leads the identity-link objective, which ignores the negative mass, by $0.017 \pm 0.003$ and $0.032 \pm 0.004$ nats per event, \texttt{HawkesConditionalLaw} by $0.021 \pm 0.004$ and $0.016 \pm 0.004$, and \texttt{HawkesEM}, whose kernels cannot be negative, by $0.050$ and $0.098$. In the excitatory dimensions the identity-link objective matches the max link on the self-inhibiting process. \texttt{HawkesEM} is the best learner in the first dimension of the mixed process, $0.014 \pm 0.002$ above the max link, as its bins follow the box $\varphi_{12}$, with a kernel RMSE of $0.042$ against $0.062$. Averaged over the four kernels, the max link has the lowest kernel RMSE on both processes, below \texttt{HawkesConditionalLaw} on $18$ and $20$ of the $20$ realizations. \texttt{HawkesConditionalLaw} also takes three to nine times as long to fit. Section~\ref{sec:linkcost} isolates the effect of the negative mass on the kernels of the inhibited dimensions.

\begin{table}[htbp]
\centering
\caption[Bivariate processes]{Bivariate processes, $20$ realizations each, fit on the first $70\%$ of the window. Dimension columns: negative log-likelihood per event on the held-out $30\%$ of that dimension minus that of the true process, in $10^{-3}$ nats, mean $\pm$ standard error; smaller is better. Mean RMSE: kernel RMSE averaged over the four kernels $\varphi_{dj}$. The inhibitory kernels are $\varphi_{11}$ of the self-inhibiting process and $\varphi_{21}$ of the mixed process.}
\label{tab:biv}
\vspace{8pt}
\begin{tabular}{lrrrr}
\toprule
learner & dimension 1 & dimension 2 & mean RMSE & median time (ms) \\
\midrule
\multicolumn{5}{l}{\emph{self-inhibiting process}} \\
{ELM, max link} & $14.1 \pm 1.8$ & $10.4 \pm 1.7$ & $0.097$ & $44$ \\
{ELM, identity link} & $30.8 \pm 4.1$ & $10.4 \pm 1.7$ & $0.116$ & $10$ \\
\texttt{HawkesEM} & $64.5 \pm 4.3$ & $19.6 \pm 2.9$ & $0.221$ & $49$ \\
\texttt{HawkesConditionalLaw} & $35.3 \pm 4.8$ & $14.5 \pm 2.4$ & $0.114$ & $393$ \\
\midrule
\multicolumn{5}{l}{\emph{mixed process}} \\
{ELM, max link} & $28.6 \pm 2.0$ & $12.7 \pm 2.5$ & $0.027$ & $112$ \\
{ELM, identity link} & $29.2 \pm 2.1$ & $45.0 \pm 6.1$ & $0.033$ & $14$ \\
\texttt{HawkesEM} & $14.5 \pm 1.5$ & $110.2 \pm 2.2$ & $0.044$ & $80$ \\
\texttt{HawkesConditionalLaw} & $33.5 \pm 3.0$ & $28.2 \pm 2.2$ & $0.033$ & $393$ \\
\bottomrule
\end{tabular}
\end{table}

\subsection{Cost and accuracy of the max link}
\label{sec:linkcost}

Table~\ref{tab:cost} compares the max link with the identity link, which leaves out the negative mass, and the active grid with the full grid. Every sample of Tables~\ref{tab:uni} and~\ref{tab:biv}, and the first $20$ realizations of the strong-inhibition design of Table~\ref{tab:coverage} at $T = 16000$, is fitted three times in turn: with the identity link, and with the max link on the active and on the full grid. The univariate samples are fitted on the whole window and the bivariate ones on the first $70\%$, as in their tables. For the bivariate processes the table shows the dimension with the inhibitory kernel.

The active grid returns the full-grid estimate: over all samples, the kernel estimates of the two grids differ by at most $1.1 \times 10^{-8}$ of their largest absolute value. It keeps $1$ to $24\%$ of the cells and is $2.3$ to $8.6$ times faster. Where the true predictor never goes below zero, the two links give the same kernel, and the identity link is four to five times faster. Where the predictor is below zero part of the time, the max link lowers the kernel RMSE, and the gain grows with that share of time: from nothing at $0.3\%$ to $8\%$, $27\%$ and $47\%$ at $2.1\%$, $2.9\%$ and $5.9\%$. The identity link therefore suffices for excitatory processes, where, by Proposition~\ref{prop:concave}, its estimate is exact whenever the negative mass at the fit is zero. Under inhibition the max link is needed, and the active grid keeps its cost at two to eight times that of the identity link.

\begin{table}[htbp]
\centering
\caption[Fit time and kernel error of the two links]{Fit time and kernel error of the identity link and of the max link, on the active and on the full grid, medians over $S$ samples. $N$: number of events; true $\lambda < 0$: share of the window where the true predictor is negative; cells kept: share of the grid cells the active grid keeps; max better: number of samples on which the max link has the lower kernel RMSE. The upper block has no inhibition, the lower block has; for the bivariate processes only the dimension with the inhibitory kernel is shown. The active and full grids give the same estimate, so one RMSE column serves both.}
\label{tab:cost}
\vspace{8pt}
\resizebox{\textwidth}{!}{%
\begin{tabular}{lrrrrrrrrrr}
\toprule
 & & & & & \multicolumn{3}{c}{fit time (ms)} & \multicolumn{3}{c}{kernel RMSE ($\times 10^{-3}$)} \\
\cmidrule(lr){6-8}\cmidrule(lr){9-11}
process & $S$ & $N$ & true $\lambda < 0$ (\%) & cells kept (\%) & identity & max, active & max, full & identity & max & max better \\
\midrule
power law & $30$ & $751$ & $0.0$ & $1.2$ & $3$ & $13$ & $92$ & $24.7$ & $24.5$ & $22$ \\
rectangular & $8$ & $9901$ & $0.0$ & $6.1$ & $31$ & $146$ & $1253$ & $46.4$ & $46.4$ & $0$ \\
sine base & $25$ & $2477$ & $0.0$ & $23.9$ & $14$ & $61$ & $141$ & $24.8$ & $24.8$ & $23$ \\
\addlinespace
inhibitory & $8$ & $10106$ & $0.3$ & $1.4$ & $35$ & $67$ & $410$ & $12.9$ & $13.4$ & $3$ \\
strong inhibition & $20$ & $11469$ & $2.1$ & $6.7$ & $39$ & $130$ & $538$ & $20.5$ & $18.7$ & $19$ \\
self-inhibiting, dimension $1$ & $20$ & $1824$ & $2.9$ & $8.3$ & $9$ & $48$ & $129$ & $117.8$ & $85.5$ & $20$ \\
mixed, dimension $2$ & $20$ & $3198$ & $5.9$ & $9.2$ & $15$ & $116$ & $338$ & $26.1$ & $14.0$ & $20$ \\
\bottomrule
\end{tabular}%
}
\end{table}

\subsection{Calibration of the intervals and bands}
\label{sec:calibration}
The intervals and bands are computed from each single fit by the formulas of Section~\ref{sec:se}. We simulate $R = 300$ independent realizations of each process in Table~\ref{tab:coverage} and fit each twice, with the default $p_\varphi = 12$ units and with $40$, both with $m^\star = 16$ and $\bar\tau = 5$. With $12$ units the ridge is its floor $1/N_d$. With $40$ the target $m^\star$ binds, and the median ridge rises to between $6/N_d$ and $43/N_d$. With $R = 300$ independent realizations a coverage has a Monte Carlo standard error of about $\sqrt{0.95 \times 0.05/300} \approx 0.013$, so values between $0.925$ and $0.975$ are consistent with correct calibration. A ratio of standard errors has one of about $0.04$.

The first two columns of the table check the $95\%$ interval $\hat\eta \pm 1.96\, \widehat{\mathrm{se}}$ for the branching ratio. \emph{Coverage} is the fraction of realizations whose interval contains the true $\eta$. \emph{Mean $\widehat{\mathrm{se}}$ / sd($\hat\eta$)} divides the average reported standard error by the actual spread of $\hat\eta$ across the realizations, so a value of one means the reported uncertainty has the right size. The other three columns check the pointwise band on $81$ lags in $[0, 4]$. They give the fraction of realizations whose band contains the target, averaged over the lags and, for the true kernel, at the lag where that fraction is lowest. The band is checked against two targets, the \emph{truth} and the \emph{mean fit}. For a given number of units every fit of a design uses the same hidden layer, drawn with \texttt{random\_state} $= 1$. The mean fit, the average fitted kernel of the other realizations, estimates the expected fit for that layer, the quantity the band is built for. It differs from the true kernel by the approximation error of the layer and the bias of the ridge.

In every design of Table~\ref{tab:coverage} the reported standard error of $\hat\eta$ is close to its actual spread, and the interval covers the true $\eta$ at close to the nominal rate. This includes inhibition and the box kernel, whose jumps the features cannot follow. These are simulation results for the designs of the table, not a general guarantee.

The pointwise band contains the mean fit at close to the nominal rate in every design, so its width matches the variability it describes. Against the true kernel it misses where the basis cannot follow the truth, such as the jumps of the box, and more so as the window grows. With $40$ units it follows the exponential kernels more closely, but the jumps of the box stay outside the span.

\begin{table}[htbp]
\centering
\caption[Coverage of the intervals and bands]{Coverage of nominal $95\%$ intervals and bands over $R = 300$ realizations per design, with $p_\varphi$ kernel units. Branching ratio: fraction of realizations whose interval $\hat\eta \pm 1.96\,\widehat{\mathrm{se}}$ contains the true $\eta$, and mean reported standard error over the spread of $\hat\eta$ across realizations (one is ideal). Pointwise band: fraction of realizations whose band contains the target, averaged over $81$ lags in $[0, 4]$, for two targets: the mean fit (the average fit of the other realizations, with the same hidden layer) and the true kernel; worst lag gives the lowest coverage of the true kernel over the lags. Coverages between $0.925$ and $0.975$ are consistent with correct calibration (Section~\ref{sec:calibration}).}
\label{tab:coverage}
\vspace{8pt}
\resizebox{\textwidth}{!}{%
\begin{tabular}{lrrrrrrrrr}
\toprule
 & & & & & \multicolumn{2}{c}{branching ratio} & \multicolumn{3}{c}{pointwise band} \\
\cmidrule(lr){6-7}\cmidrule(lr){8-10}
kernel $\varphi(\tau)$ & $\mu$ & $T$ & $\eta$ & $p_\varphi$ & coverage & mean $\widehat{\mathrm{se}}$ / $\mathrm{sd}(\hat\eta)$ & vs.\ mean fit & vs.\ truth & worst lag \\
\midrule
$\phantom{-}0.5\,e^{-2\tau}$ & $0.9$ & $5000$ & $0.25$ & $12$ & $0.96$ & $1.03$ & $0.96$ & $0.93$ & $0.69$ \\
 & & & & $40$ & $0.95$ & $1.04$ & $0.97$ & $0.97$ & $0.89$ \\
\addlinespace
$\phantom{-}0.5\,e^{-2\tau}$ & $0.9$ & $20000$ & $0.25$ & $12$ & $0.97$ & $1.07$ & $0.96$ & $0.85$ & $0.23$ \\
 & & & & $40$ & $0.97$ & $1.08$ & $0.97$ & $0.96$ & $0.72$ \\
\addlinespace
$-0.5\,e^{-2\tau}$ & $0.9$ & $5000$ & $-0.25$ & $12$ & $0.96$ & $1.05$ & $0.95$ & $0.92$ & $0.67$ \\
 & & & & $40$ & $0.96$ & $1.05$ & $0.97$ & $0.96$ & $0.85$ \\
\addlinespace
$-0.8\,e^{-2\tau}$ & $1$ & $4000$ & $-0.40$ & $12$ & $0.96$ & $1.03$ & $0.95$ & $0.88$ & $0.41$ \\
 & & & & $40$ & $0.94$ & $1.03$ & $0.96$ & $0.95$ & $0.75$ \\
\addlinespace
$-0.8\,e^{-2\tau}$ & $1$ & $16000$ & $-0.40$ & $12$ & $0.96$ & $0.99$ & $0.94$ & $0.76$ & $0.01$ \\
 & & & & $40$ & $0.97$ & $1.12$ & $0.96$ & $0.94$ & $0.44$ \\
\addlinespace
$\phantom{-}0.28\, \Ind[1 < \tau < 3.5]$ & $0.5$ & $10000$ & $0.70$ & $12$ & $0.96$ & $1.02$ & $0.95$ & $0.47$ & $0.00$ \\
 & & & & $40$ & $0.95$ & $1.02$ & $0.97$ & $0.72$ & $0.00$ \\
\bottomrule
\end{tabular}%
}
\end{table}

\FloatBarrier
\section{Conclusion}
\label{sec:conclusion}

We presented a probit extreme learning machine for nonlinear Hawkes processes. Freezing a random hidden layer makes the predictor linear in the output weights, so the exact log-likelihood under the link $\max(\lambda, 0)$ is concave. The closed-form integral of the probit leaves only the negative mass to a quadrature, which an active grid computes $2$ to $9$ times faster. Under inhibition the exact likelihood lowers the kernel error by up to a half against the identity-link objective. The final Newton matrix gives standard errors and bands, which we checked by simulation. In our designs the standard errors match the spread of the estimates, and the intervals for the branching ratios cover at close to the nominal rate under excitation and inhibition. {Against the expectation maximization and Wiener--Hopf estimators of the \texttt{tick} library it is more accurate on smooth kernels and under inhibition, and it has the lowest kernel error of all learners on both bivariate processes, while the estimators that bin the kernel remain more accurate on a discontinuous kernel. On the NNNH benchmarks where we refit that network, it is at least as accurate at a small fraction of the cost.}

The method has limitations. The link function is fixed to $\max(\lambda, 0)$, and estimating it from data is left for future work. The concavity holds for any convex and log-concave link, but only for $\max(\lambda, 0)$ does the compensator split into a closed form and the negative mass; a link such as the exponential would need a quadrature of the whole compensator. The objective is the exact log-likelihood of that link up to the softplus smoothing error, at most $\delta T \log 2$, and the quadrature error of the grid. Both can be made small at a cost linear in the window length and in the number of events. Under strong inhibition, where the rate is clipped to zero for a stretch after each event, the data say nothing about the kernel at those lags beyond the clipping, and the estimate there is set by the ridge rather than by the likelihood. Theory guarantees the intervals for the branching ratios only without the ridge, for excitatory processes with a constant base intensity and kernels in the span of the features. The kernels of our simulations do not lie in that span. Elsewhere, including under inhibition, the evidence for them is the simulation of Section~\ref{sec:calibration}. Confidence bands for the true kernel would need a basis that grows with the window. {The lag horizon $\bar\tau$ is set by the user; the check of Section~\ref{sec:features} detects a horizon that is too short, but we have not automated the choice.} The base network describes the base intensity on the fitted window and is not designed to extrapolate it beyond that window. A dense design matrix costs time quadratic in the number of events, a cost shared by likelihood-based Hawkes estimators, which the rapidly decaying basis reduces to linear when the kernel memory is short relative to the horizon.

\paragraph{Software and data availability.} The open-source \texttt{numpy}/\texttt{scipy} package \texttt{hawkelm}, with a \texttt{tick}-compatible interface, is at \url{https://github.com/RiskLabIISc/Hawkelm} under the BSD-3-Clause license.
Its \texttt{experiments} directory reproduces every table and figure.

\clearpage
\bibliographystyle{plainnat}
\bibliography{references}

\appendix

\section{Proofs and derivations}
\label{app:proofs}

\begin{proof}[Proof of Proposition~\ref{prop:concave}]
\step{1: $P_d$ is convex}
For a fixed time $s$, the integrand of $P_d$ is the convex function $\max(-x, 0)$ of $x = \bbeta_d^\top \bx_d(s)$, which is linear in the weights, so it is convex in the weights \citep[Section~3.2.2]{boyd2004}. An integral over $s$ of convex functions is convex \citep[Section~3.2.1]{boyd2004}, so $P_d$ is convex.

\step{2: $\mathcal{L}^{\max}_d$ is concave}
In \eqref{eq:max-objective} each term $\log\big(\bbeta_d^\top \bx_d(t_n)\big)$ is the concave logarithm of a number linear in the weights, hence concave by the same rule. The term $-\bbeta_d^\top \bc_d$ is linear, and $-P_d$ is concave by Step~1. A sum of concave functions is concave, so $\mathcal{L}^{\max}_d$ is concave on the feasible set.

\step{3: the identity-link maximizer}
Since $P_d \ge 0$, $\mathcal{L}^{\max}_d \le \mathcal{L}_d$ everywhere: the identity-link objective lies above the exact one. If $P_d(\hat\bbeta_d) = 0$ the two touch at $\hat\bbeta_d$, and for every feasible $\bbeta_d$ \[
\mathcal{L}^{\max}_d(\hat\bbeta_d) \overset{P_d(\hat\bbeta_d) = 0}{=} \mathcal{L}_d(\hat\bbeta_d) \overset{\hat\bbeta_d \text{ maximizes } \mathcal{L}_d}{\ge} \mathcal{L}_d(\bbeta_d) \overset{P_d \ge 0}{\ge} \mathcal{L}^{\max}_d(\bbeta_d).
\]

\step{4: the penalty}
Subtracting the same convex penalty from both objectives keeps Step~2, as concave minus convex is concave, and keeps every relation in Step~3, as the penalty cancels on both sides.
\end{proof}

\begin{lemma}
\label{lem:softplus}
With $\sigma(x) = 1/(1 + e^{-x})$, (i) $\rho_\delta'(x) = \sigma(x/\delta)$, (ii) $\rho_\delta''(x) = \sigma(x/\delta)\big(1 - \sigma(x/\delta)\big)/\delta > 0$, so $\rho_\delta$ is strictly convex, and (iii) $\rho_\delta(x) - \max(x, 0) = \delta\log\big(1 + e^{-|x|/\delta}\big) \in (0, \delta\log 2]$.
\end{lemma}
\begin{proof}
Parts (i) and (ii) follow by differentiating twice, with $\sigma' = \sigma(1 - \sigma)$. For (iii), factor $e^{x/\delta}$ out of the logarithm when $x \ge 0$. The gap is largest at $x = 0$.
\end{proof}

\paragraph{Accuracy of the quadrature.} The smoothing overstates the midpoint sum by at most $\delta T \log 2$, by Lemma~\ref{lem:softplus}(iii), an excess concentrated where the predictor is within a few $\delta$ of zero. \citet{bonnet2025} smooth the link with the same function and bound its effect on the objective together with that of a Riemann sum for the compensator. The midpoint rule is accurate to $O(h^2)$ where the integrand is smooth, and to $O(h)$ in the cell of each event, where the predictor jumps. The default $h = \bar\tau/(8 p_\varphi)$ makes the grid follow the time unit and the resolution of the basis.

\paragraph{Gradient and Hessian.} With $\lambda_n = \tilde\bx_d(t_n)^\top\tilde\bbeta_d$ and $\nu_r = \tilde\bx_d(u_r)^\top\tilde\bbeta_d$, both linear in $\tilde\bbeta_d$, the chain rule and Lemma~\ref{lem:softplus}(i)--(ii) give
\begin{equation}
\label{eq:gradsum}
\tilde g_d = \sum_n \frac{\tilde\bx_d(t_n)}{\lambda_n} - \tilde\bc_d + h\sum_r \zeta_r\,\tilde\bx_d(u_r), \qquad
J_d = \sum_n \frac{\tilde\bx_d(t_n)\tilde\bx_d(t_n)^\top}{\lambda_n^2} + \frac{h}{\delta}\sum_r \zeta_r(1-\zeta_r)\,\tilde\bx_d(u_r)\tilde\bx_d(u_r)^\top,
\end{equation}
which is \eqref{eq:gradient} written as sums over events and cells. The weights $1/\lambda_n^2$ and $(h/\delta)\zeta_r(1-\zeta_r)$ are positive, so $J_d \succeq 0$ and $J_d + \Gamma_d \succ 0$, and the step \eqref{eq:penalized} maximizes the second-order expansion of $F_d$.
\section{Truncation, column scales and time units}
\label{app:scale}

\paragraph{Truncation of the history sums.} 

Kernel unit $i$ falls below $\Phi(-z_{\text{tail}})$, with $z_{\text{tail}} = 12$ and $\Phi(-12) \approx 1.8 \times 10^{-33}$, beyond the lag $\tau^{\max}_i = (b_i + z_{\text{tail}})/|\omega_i|$. The history sum of unit $i$ therefore skips the events more than $\tau^{\max}_i$ in the past, and no unit looks back further than $\tau_{\max} = \max_i \tau^{\max}_i$. Each skipped term is below $1.8 \times 10^{-33}$, far below the rounding error of double precision arithmetic, about $10^{-16}$ relative, so the truncated features equal the full ones as computed in floating point. At a fixed event rate each history sum then involves a bounded number of recent events, and building the design costs $O(Np)$ operations instead of $O(N^2 p)$.

\paragraph{Column scales.} 
The kernel column of source $j$ and unit $i$ holds, at each event of $d$, the history sum $H_{dj,i}(t) = \sum_{k} f_i(t - t^j_k)$, with $f_i(\tau) = \Phi(\omega_i\tau + b_i)$. It adds up the responses of unit $i$ to the earlier events of $j$. The scale $s_{dj,i}$ of the column is its expected norm if the events of $j$ were a Poisson process at their mean rate $\bar\lambda_j$,
\begin{equation}
\label{eq:scale}
s_{dj,i} = \Big(N_d \big(\bar\lambda_j\, \kappa_i + \big(\bar\lambda_j\, G(b_i)/|\omega_i|\big)^2\big)\Big)^{1/2}, \qquad \kappa_i = \int_0^\infty \Phi(\omega_i \tau + b_i)^2\, d\tau.
\end{equation}
By Campbell's theorem \citep{kingman1993}, a Poisson process of rate $\bar\lambda_j$ gives $\E H = \bar\lambda_j G(b_i)/|\omega_i|$ and $\operatorname{Var} H = \bar\lambda_j\kappa_i$, and by the Slivnyak--Mecke theorem the same holds at the events of $d$, including when $d = j$. Summing $\E H^2 = \operatorname{Var} H + (\E H)^2$ over the $N_d$ events gives \eqref{eq:scale}.

We do not scale by the observed norm $\big(\sum_{n: d_n = d} H_{dj,i}(t_n)^2\big)^{1/2}$. Under strong inhibition no event follows another closely, so a unit whose transition lies at lags shorter than the gaps between events has a nearly zero column. Its observed norm, and with it the penalty on its weight, would nearly vanish, and the weight would be set by neither the data nor the ridge.

\paragraph{Time units.} Multiply every event time, the window and the horizon $\bar\tau$ by $\vartheta > 0$. Table~\ref{tab:scaling} lists how each quantity changes. The proof shows that the rescaled objective at weights $\bbeta_d$ equals the original objective at $\vartheta\bbeta_d$, up to a constant.

\step{1: features} The centers $m_i$ and widths $\ell_i$ scale with $\bar\tau$, so $\omega_i$ is divided by $\vartheta$ and $b_i = -\omega_i m_i$ is unchanged. The base slopes $v_i$ scale with $1/T$. Every feature is therefore the same function of the rescaled time, and the designs $X_d$ and $U_d$ are unchanged, while $\bc_d$, an integral over time, is multiplied by $\vartheta$.

\step{2: log-likelihood} Write $\bbeta' = \vartheta\bbeta_d$. Then \[
\log(\bbeta_d^\top \bx_d) = \log(\bbeta'^\top \bx_d) - \log\vartheta, \qquad \bbeta_d^\top(\vartheta\bc_d) = \bbeta'^\top\bc_d,
\] so the rescaled $\mathcal{L}_d$ at $\bbeta_d$ equals the original $\mathcal{L}_d$ at $\bbeta'$ minus $N_d\log\vartheta$.

\step{3: negative mass} The temperature $\delta = 0.01\,N_d/T$ is divided by $\vartheta$, and the cell width $h = \bar\tau/(8p_\varphi)$ is multiplied by $\vartheta$, so the number of cells is unchanged. Since $\rho_{\delta/\vartheta}(x/\vartheta) = \rho_\delta(x)/\vartheta$, each term $h\,\rho_\delta(-\lambda_d(u_r))$ at $\bbeta_d$ equals the original term at $\bbeta'$.

\step{4: penalty} The column scales \eqref{eq:scale} are unit-free, since $\bar\lambda_j\kappa_i$ and $\bar\lambda_j G(b_i)/|\omega_i|$ are, so $S$, the Gram eigenvalues $\xi_i$, $\gamma_d$ and $m^\star$ are unchanged. Through $\bar\lambda_d^{-2}$, $\Gamma_d$ is multiplied by $\vartheta^2$, so \[
\tfrac12 (S\bbeta_d)^\top \vartheta^2\Gamma_d\, (S\bbeta_d) = \tfrac12 (S\bbeta')^\top \Gamma_d\, (S\bbeta').
\]

\step{5: conclusion} By Steps 2 to 4 the rescaled $F_d$ at $\bbeta_d$ is the original $F_d$ at $\vartheta\bbeta_d$ minus a constant, so the rescaled maximizer is $\hat\bbeta_d/\vartheta$. The Newton iteration also stops at the same fit. Its stopping rule multiplies two numbers: the mean event rate $\bar\lambda_d = N_d/T$, and the norm of the gradient $\tilde g_d - \Gamma_d \tilde\bbeta_d$ of $F_d$ in the standardized weights $\tilde\bbeta_d = S\bbeta_d$. The rescaled $F_d$ at $\bbeta_d$ is the original at $\vartheta\bbeta_d$, and $S$ is unchanged by Step 4, so by the chain rule the gradient is multiplied by $\vartheta$. The mean rate is divided by $\vartheta$, so the product is unchanged. Each kernel $\varphi_{dj}(\tau)$ becomes $\varphi_{dj}(\tau/\vartheta)/\vartheta$, whose integral, the branching ratio, is unchanged, and the log-likelihood per event falls by $\log\vartheta$.

\begin{table}[htbp]
\centering
\caption{How each quantity changes when all times are multiplied by $\vartheta$.}
\label{tab:scaling}
\vspace{4pt}
\small
\begin{tabular}{lp{0.75\linewidth}}
\toprule
multiplied by & quantities \\
\midrule
$\vartheta$ & event times, $T$, $\bar\tau$, $m_i$, $\ell_i$, $h$, $\bc_d$ \\
$1$ & features $\bx_d$ as functions of rescaled time, $b_i$, $a_i$, $X_d$, $U_d$, $S$, $\xi_i$, $\gamma_d$, $m^\star$, $M$, $\eta_{dj}$, $F_d$ up to a constant \\
$1/\vartheta$ & $\omega_i$, $v_i$, $\bar\lambda_d$, $\delta$, weights $\bbeta_d$, predictor $\lambda_d$ \\
$\vartheta^2$ & $\Gamma_d$ \\
\bottomrule
\end{tabular}
\end{table}

\section{The active grid}
\label{app:active}

\paragraph{Cells far from zero.} The active grid leaves out the cells where the predictor is well above zero. This paragraph bounds what such a cell adds to the objective. Let $z > 0$, and let the predictor at a cell midpoint be $\nu \ge z\delta$, so that $y = \nu/\delta \ge z$. Then
\begin{equation}
\label{eq:tail}
0 < \rho_\delta(-\nu) \le \delta e^{-z}, \qquad 0 < \rho_\delta'(-\nu) \le e^{-z}, \qquad 0 < \rho_\delta''(-\nu) \le e^{-z}/\delta.
\end{equation}
\step{1: value} By definition $\rho_\delta(-\nu) = \delta\log(1 + e^{-y})$. Since $\log(1 + x) \le x$ for $x \ge 0$, this is at most $\delta e^{-y} \le \delta e^{-z}$.

\step{2: slope} By Lemma~\ref{lem:softplus}(i), $\rho_\delta'(-\nu) = \sigma(-y) = 1/(1 + e^{y})$. The denominator exceeds $e^{y}$, so this is below $e^{-y} \le e^{-z}$.

\step{3: curvature} By Lemma~\ref{lem:softplus}(ii), $\rho_\delta''(-\nu) = \sigma(-y)\big(1 - \sigma(-y)\big)/\delta$. The factor $1 - \sigma(-y)$ is below one, so by Step 2 this is below $e^{-z}/\delta$. All three quantities are positive, since $0 < \sigma < 1$.

\step{4: one cell} By \eqref{eq:Fd} and \eqref{eq:gradsum}, cell $r$ adds $-h\rho_\delta(-\nu_r)$ to the objective, $h\rho_\delta'(-\nu_r)\, \tilde\bx_d(u_r)$ to its gradient and $-h\rho_\delta''(-\nu_r)\, \tilde\bx_d(u_r)\tilde\bx_d(u_r)^\top$ to its Hessian. So a cell where the predictor is at least $z\delta$ changes them by at most $h\delta e^{-z}$, $h e^{-z}\|\tilde\bx_d(u_r)\|$ and $(h/\delta)\, e^{-z}\, \tilde\bx_d(u_r)\tilde\bx_d(u_r)^\top$.

\paragraph{A cheap predictor.} The predictor is the base plus one copy of each kernel per past event, \[
\lambda_d(u) = \mu_d(u) + \sum_j \sum_{k: t^j_k < u} \varphi_{dj}(u - t^j_k).
\] We evaluate the base exactly. Each kernel we replace by its piecewise linear interpolant $L_h\varphi_{dj}$ through the values $\varphi_{dj}(0), \varphi_{dj}(h), \dots, \varphi_{dj}((K - 1)h)$, set to zero beyond $(K - 1)h$, with $K = \lceil \tau_{\max}/h \rceil + 3$. The table then reaches at least $2h$ beyond $\tau_{\max}$, the longest lag the design uses (Appendix~\ref{app:scale}). With midpoints $u_r = (r + \tfrac12)h$, write an event as $t_k = (c_k + f_k + \tfrac12)h$, with $c_k$ an integer and $f_k \in [0, 1)$, so that $u_{c_k} \le t_k < u_{c_k + 1}$. Its lag to the midpoint $u_{c_k + n}$, $n \ge 1$, is $(n - f_k)h$, where \[
L_h\varphi_{dj}\big((n - f_k)h\big) = f_k\, \varphi_{dj}\big((n - 1)h\big) + (1 - f_k)\, \varphi_{dj}(nh),
\] and the earlier midpoints get nothing. So the event acts as a weight $1 - f_k$ on cell $c_k$ and $f_k$ on cell $c_k + 1$. The kernel part of $\tilde\lambda_d$ is the convolution of these cell weights with the table, minus two terms at its ends: the term $(1 - f_k)\varphi_{dj}(0)$ that each event puts on its own cell $c_k$, and the term $f_k\varphi_{dj}((K - 1)h)$ that it puts on cell $c_k + K$, beyond the reach of the table.

The convolution is computed for all cells at once by fast Fourier transforms of blocks of cells (overlap-add). The blocks have length $O(K \log K)$, whatever $M$ is, so a pair of dimensions costs $O(M \log K)$ operations for $K \le M$. With the default $h$, $\tau_{\max} \le 3\bar\tau$ and hence $K \le 24 p_\varphi + 3$.

\begin{lemma}
\label{lem:interp}
Let $\lambda_d$ be the predictor of the design, in which each kernel unit is truncated at its own cutoff $\tau^{\max}_i$. For every cell of width $h$,
\[
\big|\tilde\lambda_d(u_r) - \lambda_d(u_r)\big| \le E_d(u_r) := \sum_{j} \Big(\frac{h^2}{8} B_{dj} + \epsilon_{dj}\Big)\, n_j(u_r), \qquad B_{dj} = \frac{1}{\sqrt{2\pi e}} \sum_i |w_{dj,i}|\, \omega_i^2,
\]
with $n_j(u_r)$ the number of events of dimension $j$ in $[u_r - (K - 1)h, u_r)$ and $\epsilon_{dj} = \Phi(-z_{\text{tail}}) \sum_i |w_{dj,i}|$.
\end{lemma}
\begin{proof}
 \step{1: one term per event} The base is evaluated exactly in both predictors, so the error comes from the kernel terms. An event contributes to $\tilde\lambda_d(u_r)$ only if its lag is at most $(K - 1)h$, and to $\lambda_d(u_r)$ only if its lag is below $\tau_{\max} < (K - 1)h$. Write $\varphi^{\mathrm{tr}}_{dj}$ for the kernel as the design computes it, with each unit truncated at its cutoff. By the triangle inequality, the error is at most the sum over the $n_j(u_r)$ such events of each source $j$ of
\[
\big|L_h\varphi_{dj}(\tau) - \varphi^{\mathrm{tr}}_{dj}(\tau)\big| \le \big|L_h\varphi_{dj}(\tau) - \varphi_{dj}(\tau)\big| + \big|\varphi_{dj}(\tau) - \varphi^{\mathrm{tr}}_{dj}(\tau)\big|,
\]
with $\tau$ the lag of the event. Steps 2 and 3 bound the first term, and Step 4 the second.

\step{2: interpolation error} Let $\tau \in [(n - 1)h, nh]$ with $1 \le n \le K - 1$. On this interval $L_h\varphi_{dj}$ is the linear interpolant of $\varphi_{dj}$ between the end points. For a function $f$ twice continuously differentiable on an interval $[a, b]$ of length $h$, the linear interpolant $Lf$ satisfies, for some $\xi \in [a, b]$ and since $|(x - a)(x - b)| \le h^2/4$, \[
f(x) - Lf(x) = \tfrac12 f''(\xi)(x - a)(x - b), \qquad |f(x) - Lf(x)| \le \tfrac{h^2}{8}\max_{[a, b]}|f''|.
\] The kernel $\varphi_{dj}$ is a finite sum of smooth units, so $|L_h\varphi_{dj}(\tau) - \varphi_{dj}(\tau)| \le \tfrac{h^2}{8}\sup|\varphi_{dj}''|$.

\step{3: bound on the curvature} Differentiating \eqref{eq:kernel} twice gives \[
\varphi_{dj}''(\tau) = \sum_i w_{dj,i}\, \omega_i^2\, \Phi''(\omega_i \tau + b_i), \qquad \Phi''(y) = \phi'(y) = -y\phi(y).
\] By the triangle inequality, $|\varphi_{dj}''(\tau)| \le \sum_i |w_{dj,i}|\, \omega_i^2\, |\Phi''(\omega_i\tau + b_i)|$. The function $|y\phi(y)|$ is largest at $|y| = 1$, where it equals $1/\sqrt{2\pi e}$. Hence $|\varphi_{dj}''(\tau)| \le B_{dj}$ for every $\tau$.

\step{4: truncation} The design keeps unit $i$ of an event only at lags below that unit's cutoff $\tau^{\max}_i$, and drops the unit's term at longer lags, while the table keeps every unit at every lag. Beyond $\tau^{\max}_i$, $\Phi(\omega_i\tau + b_i) \le \Phi(-z_{\text{tail}})$, so each dropped term is at most $|w_{dj,i}|\Phi(-z_{\text{tail}})$, and $|\varphi_{dj}(\tau) - \varphi^{\mathrm{tr}}_{dj}(\tau)| \le \epsilon_{dj}$. With Steps 2 and 3, each event errs by at most $\tfrac{h^2}{8}B_{dj} + \epsilon_{dj}$, and summing over the events gives $E_d(u_r)$.
\end{proof}

\paragraph{Selecting and checking the cells.} Algorithm~\ref{alg:active} gives the steps. With $\underline\nu_r = \tilde\lambda_d(u_r) - E_d(u_r)$, a lower bound of the predictor in cell $r$ by Lemma~\ref{lem:interp}, it keeps the cells $A = \{r : \underline\nu_r < z_{\text{act}}\delta\}$, with $z_{\text{act}} = 20$, together with the last cell if it is shorter than $h$. On these cells Algorithm~\ref{alg:fit} maximizes $F_{d,A}$, the objective \eqref{eq:Fd} with the grid sum over $A$ only. The set $A$ only grows, so the loop ends, on our samples after one or two rounds. The last step checks the bound $C_d$ of Proposition~\ref{prop:active} on the gradient of the cells left out.

\begin{algorithm}[htbp]
\caption{Active grid for dimension $d$ (Section~\ref{sec:active}).}
\label{alg:active}
\begin{algorithmic}[1]
\State $\hat\bbeta_d \gets$ maximizer of the identity-link objective \eqref{eq:objective} \Comment{Algorithm~\ref{alg:fit} without $U_d$}
\State $\underline\nu_r \gets \tilde\lambda_d(u_r) - E_d(u_r)$ at $\hat\bbeta_d$ for every cell \Comment{$\tilde\lambda_d$ by FFT convolution}
\State $A \gets \{r : \underline\nu_r < z_{\text{act}}\delta\}$
\For{round $= 1, \dots, 10$}
  \State $\hat\bbeta_d \gets$ maximizer of $F_{d,A}$ by Algorithm~\ref{alg:fit}, started from $\hat\bbeta_d$ \Comment{rows of $U_d$ for $A$ only}
  \State recompute $\underline\nu_r$ at $\hat\bbeta_d$; $A' \gets A \cup \{r : \underline\nu_r < z_{\text{act}}\delta\}$
  \If{$A' = A$} \textbf{break} \EndIf
  \State $A \gets A'$
\EndFor
\State $C_d \gets \bar\lambda_d\, h \sum_{r \notin A} e^{-\underline\nu_r/\delta}\, \|\tilde\bx_d(u_r)\|$ \Comment{bound on the left-out gradient}
\If{$A$ did not settle in $10$ rounds \textbf{or} $C_d > \mathrm{tol}$}
  \State $\hat\bbeta_d \gets$ maximizer of $F_d$ on all cells by Algorithm~\ref{alg:fit}, started from $\hat\bbeta_d$
\EndIf
\State \Return $\hat\bbeta_d$
\end{algorithmic}
\end{algorithm}

\begin{proposition}
\label{prop:active}
Let $\hat\bbeta_d$ meet the stopping rule of Algorithm~\ref{alg:fit} on the kept cells, $\bar\lambda_d\|\nabla F_{d,A}(\hat\bbeta_d)\| \le \mathrm{tol}$, with the gradient taken in the standardized weights $\tilde\bbeta_d$ as in that rule. Let every left-out cell $r \notin A$ have width $h$ and $\underline\nu_r = \tilde\lambda_d(u_r) - E_d(u_r) \ge z_{\text{act}}\delta$ at $\hat\bbeta_d$. Then
\[
0 \le F_{d,A}(\hat\bbeta_d) - F_d(\hat\bbeta_d) \le h\delta \sum_{r \notin A} e^{-\underline\nu_r/\delta}
\qquad \text{and} \qquad
\bar\lambda_d\big\|\nabla F_d(\hat\bbeta_d)\big\| \le \mathrm{tol} + C_d,
\]
where $C_d = \bar\lambda_d\, h \sum_{r \notin A} e^{-\underline\nu_r/\delta}\, \|\tilde\bx_d(u_r)\|$. In particular, if $C_d \le \mathrm{tol}$, the estimate meets the full-grid stopping rule with the tolerance doubled: $\bar\lambda_d\|\nabla F_d(\hat\bbeta_d)\| \le 2\,\mathrm{tol}$.
\end{proposition}
\begin{proof}
 \step{1: the left-out cells are far from zero} The predictor in cell $r$ is $\nu_r = \lambda_d(u_r)$. Lemma~\ref{lem:interp} gives $\nu_r \ge \tilde\lambda_d(u_r) - E_d(u_r) = \underline\nu_r$, and for a left-out cell $\underline\nu_r \ge z_{\text{act}}\delta$ by the hypothesis. So every left-out cell meets the condition of \eqref{eq:tail} with $z = \underline\nu_r/\delta$, which Steps 2 and 3 use.

\step{2: the objective} $F_{d,A}$ and $F_d$ differ only by the grid terms of the left-out cells: $F_{d,A} - F_d = h\sum_{r \notin A} \rho_\delta(-\nu_r)$. By \eqref{eq:tail}, each term is positive and $\rho_\delta(-\nu_r) \le \delta e^{-\underline\nu_r/\delta}$. Summing over the left-out cells gives the first claim.

\step{3: the gradient} By \eqref{eq:gradsum}, the dropped part $F_{d,A} - F_d$ has gradient $-h\sum_{r \notin A} \rho_\delta'(-\nu_r)\, \tilde\bx_d(u_r)$ in the standardized weights. By the triangle inequality and $0 < \rho_\delta'(-\nu_r) \le e^{-\underline\nu_r/\delta}$ from \eqref{eq:tail}, its norm is at most $h\sum_{r \notin A} e^{-\underline\nu_r/\delta}\, \|\tilde\bx_d(u_r)\| = C_d/\bar\lambda_d$.

\step{4: the full-grid gradient} Since $F_d = F_{d,A} - (F_{d,A} - F_d)$, the triangle inequality, the stopping rule and Step 3 give \[
\bar\lambda_d\big\|\nabla F_d(\hat\bbeta_d)\big\| \le \bar\lambda_d\big\|\nabla F_{d,A}(\hat\bbeta_d)\big\| + \bar\lambda_d\big\|\nabla(F_{d,A} - F_d)(\hat\bbeta_d)\big\| \le \mathrm{tol} + C_d,
\] which is at most $2\,\mathrm{tol}$ when $C_d \le \mathrm{tol}$.
\end{proof}

The bound $C_d$ needs no rows of the left-out cells. A base feature is at most one, and a kernel feature of source $j$, a sum over recent events of $j$, is at most their number $n_j(u_r)$. The standardized features divide column $c$ by $S_{cc}$, the diagonal entry of the scale matrix $S$ (Section~\ref{sec:estimation}), which is $s_{dj,i}$ for a kernel column. Hence \[
\|\tilde\bx_d(u_r)\| \le \Big(\sum_{c} S_{cc}^{-2} + \sum_j n_j(u_r)^2 \sum_i s_{dj,i}^{-2}\Big)^{1/2},
\] where $c$ runs over the base columns. We use this bound for $\|\tilde\bx_d(u_r)\|$ in $C_d$, which can only enlarge it. The per-cell factor $e^{-\underline\nu_r/\delta}$ is essential, since bounding it by $e^{-z_{\text{act}}}$ throughout would add up over the many left-out cells.

The covariance \eqref{eq:cov} is computed from the Newton matrix on the kept cells. By \eqref{eq:tail}, each left-out cell would add at most $(h/\delta)\, e^{-\underline\nu_r/\delta}\, \tilde\bx_d(u_r)\tilde\bx_d(u_r)^\top$ to that matrix, with $e^{-\underline\nu_r/\delta} \le e^{-20} \approx 2 \times 10^{-9}$. Each such term is positive semidefinite, so leaving it out can only make $J_d$ smaller and $(J_d + \Gamma_d)^{-1}$ larger. At the same weights, the standard errors on the active grid are therefore never below those on the full grid.

\makeatletter\setlength{\@fptop}{0pt}\makeatother 
\section{Notation and experimental details}
\label{app:tables}

Table~\ref{tab:notation} collects the notation, Table~\ref{tab:dgp} lists every simulated process with its simulator and the lag horizon of the estimator, and Table~\ref{tab:ticksettings} gives the settings of the \texttt{tick} learners of Section~\ref{sec:tick}. The paragraphs below describe the held-out score and the sensitivity study. Two bugs of \texttt{tick} 0.8.0.2 that raise errors are worked around in the experiment code. Neither changes an estimate that \texttt{tick} returns.

\paragraph{Held-out score.} The score of Section~\ref{sec:tick} uses $\max(\lambda, 0)$ for every learner. For a learner with nonnegative kernels the predictor stays positive and $\max(\lambda, 0) = \lambda$, so the rule matters only for \texttt{HawkesConditionalLaw}, whose signed kernels need it to give a valid rate. The compensator is the trapezoid rule on a grid of step $0.1$, which is separate from the estimator's own grid. Each event intensity is floored at $10^{-3}$ times the held-out mean event rate, so that a rate that vanishes at an event scores a finite value. Some realizations are harder than others for every learner. Subtracting the scores of two learners on the same realization removes that shared part, so the standard errors of the differences are smaller than those of Table~\ref{tab:tick}. The $200$ realizations of each process use the seeds $1000$ to $1199$ for the power law, $2000$ to $2199$ for the rectangular kernel and $3000$ to $3199$ for the inhibitory kernel.

\begin{figure}[htbp]
\centering
\includegraphics[width=\linewidth]{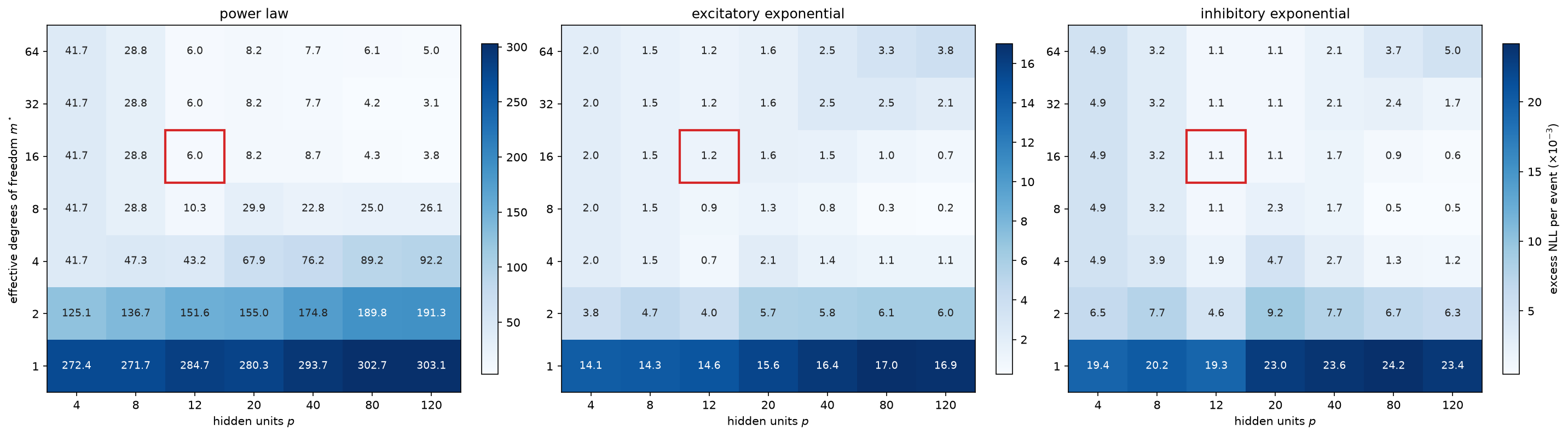}
\caption{Excess held-out negative log-likelihood per event over the true process ($\times 10^{-3}$; lower and lighter is better) against the number of units $p$ and the target $m^\star$, averaged over three hidden layers. The red box is the default.}
\label{fig:sensitivity}
\end{figure}

\paragraph{Sensitivity study.} We vary the number of hidden units $p$ per kernel and the target $m^\star$ of Section~\ref{sec:sensitivity} jointly, $p \in \{4, 8, 12, 20, 40, 80, 120\}$ and $m^\star \in \{1, 2, 4, 8, 16, 32, 64\}$, on three univariate processes: the power law kernel of Table~\ref{tab:uni}, an excitatory exponential kernel $\varphi(\tau) = 0.5\, e^{-2\tau}$, and the inhibitory kernel $\varphi(\tau) = -0.5\, e^{-2\tau}$. The two exponential processes share $\mu = 0.9$ and $T = 14000$, and the power law uses $T = 100000$ so that its held-out set also has a few thousand events. Each process is a single realization used by no other experiment, so the study does not reuse the samples of Tables~\ref{tab:uni} and~\ref{tab:tick}. Each of the $49$ settings is fit with the max link and three independent draws of the frozen hidden layer and scored by the held-out rule of Section~\ref{sec:tick}. Figure~\ref{fig:sensitivity} reports the mean excess held-out negative log-likelihood per event over the true process. When $m^\star \ge p$ the target cannot be reached, the ridge is its floor $1/N_d$, and the cells of a column coincide. Each panel has its own color scale. All $441$ fits reach a gradient norm below $10^{-7}$ within fifteen Newton steps, including those of the inhibitory process.

Too little complexity underfits: $m^\star \le 2$ costs $0.004$ to $0.30$ nats per event, the most on the power law, which also underfits at $m^\star \le 8$ and at $p \le 8$. For $m^\star \in \{16, 32\}$ and $p \ge 12$ the excess stays below $0.009$ on every process, a broad plateau on which more units do not hurt. Large complexity overfits mildly, up to $0.005$ at $m^\star = 64$ and $p = 120$. The default lies on the plateau, within $0.003$ nats per event of the best setting for every process. Each process is a single realization, so differences of a thousandth between neighboring settings are within the sampling variability of the held-out score.

\begin{table}[htbp]
\centering
\caption{Notation.}
\label{tab:notation}
\vspace{4pt}
\small
\begin{tabular}{ll}
\toprule
symbol & meaning \\
\midrule
$\mathcal{E} = (t_n, d_n)$ & events: times and dimensions \\
$N_d$, $\bar\lambda_d = N_d/T$ & number of events and mean event rate of dimension $d$ \\
$\lambda_d$, $\lambda^*_d = \max(\lambda_d, 0)$ & linear predictor and intensity of dimension $d$ \\
$\mu_d$, $\varphi_{dj}$, $\eta_{dj}$ & base intensity, kernel from $j$ into $d$, branching ratio \\
$p_\mu$, $p_\varphi$ & numbers of base and kernel units \\
$D$, $q = 1 + p_\mu + D p_\varphi$ & number of dimensions, output weights per dimension \\
$v_i, a_i$; $\omega_i, b_i$ & slopes and offsets of the base and of the kernel units \\
$m_i$, $\ell_i$ & center and width of the transition of kernel unit $i$ \\
$\bar\tau$ & lag horizon of the kernel basis \\
$z^\star = 3$, $z_{\text{tail}} = 12$, $z_{\text{act}} = 20$ & half-width, truncation and active-grid cutoff (standard units) \\
$\tau^{\max}_i$, $\tau_{\max}$ & lag beyond which unit $i$, or every unit, is below $\Phi(-z_{\text{tail}})$ \\
$\Phi$, $\phi$, $G$ & standard normal distribution, density, and antiderivative \eqref{eq:G} \\
$H_{dj,i}$ & history sum of target $d$, source $j$ and kernel unit $i$ \\
$\bx_d$, $\bbeta_d$, $\bc_d$ & features, output weights, and integrated features of dimension $d$ \\
$X_d$, $U_d$ & designs at the events ($N_d \times q$) and at the grid midpoints ($M \times q$) \\
$P_d$, $P_{d,\delta}$ & negative mass, and its smoothed midpoint sum \\
$\rho_\delta$, $\sigma$, $\delta$ & softplus, logistic function, softplus temperature \\
$h$, $M$, $u_r$ & grid cell width, number of cells, cell midpoints \\
$S$, $s_{dj,i}$, $\kappa_i$ & diagonal $q \times q$ column scales, scale of column $H_{dj,i}$, its $\kappa_i$ \eqref{eq:scale} \\
$\tilde\bbeta_d = S\bbeta_d$, $\tilde X_d$, $\tilde U_d$, $\tilde\bc_d$ & standardized coordinates \\
$\Gamma_d$, $\gamma_d$, $\varepsilon_0$ & penalty matrix \eqref{eq:Gamma}, kernel ridge, jitter \\
$m^\star$, $\xi_i$ & target effective degrees of freedom, eigenvalues of the kernel Gram matrix \\
$F_d$, $F_{d,A}$ & penalized objective \eqref{eq:Fd}, and the same over the kept cells $A$ \\
$\tilde g_d$, $J_d$ & gradient and negative Hessian of the smoothed log-likelihood \eqref{eq:gradient} \\
$\varsigma$, $\mathrm{tol}$ & Newton step size, stopping tolerance \\
$\tilde\lambda_d$, $E_d(u_r)$, $\underline\nu_r$ & approximate predictor, its error bound, lower bound of the predictor \\
$A$, $C_d$ & cells kept by the active grid, bound on the gradient of the others \\
$V_d$ & covariance \eqref{eq:cov} \\
$\vartheta$ & factor of a change of time unit \\
\bottomrule
\end{tabular}
\end{table}

\begin{table}[htbp]
\centering
\caption[Simulated processes]{Simulated processes. $s(t) = 0.4\,\big(\sin(2\pi \cdot 0.0004\, t - 1000) + 1.1\big)$; a box $c$ on $(l, u)$ equals $c$ there and zero elsewhere. $\bar\tau$: lag horizon of the estimator. Runs: number of realizations, for two entries in Tables~\ref{tab:uni} and~\ref{tab:tick}. Simulator: thinning of $\max(\lambda, 0)$ in our code, the reference code of NNNH, or \texttt{tick}.}
\label{tab:dgp}
\vspace{4pt}
\small
\setlength{\tabcolsep}{4pt}
\begin{tabular}{lllrrrl}
\toprule
process & base intensity & kernels & $T$ & $\bar\tau$ & runs & simulator \\
\midrule
\multicolumn{7}{l}{\emph{Section~\ref{sec:nhpp}: base intensity only}} \\
exponential & $0.5\,e^{-0.001t}$ & none & $3000$ & -- & $25$ & thinning \\
parabola & $2 \times 10^{-7}(1.5t - 2000)^2$ & none & $3000$ & -- & $25$ & thinning \\
constant & $0.5$ & none & $3000$ & -- & $25$ & thinning \\
sine & $s(t)$ & none & $5000$ & -- & $25$ & thinning \\
\multicolumn{7}{l}{\emph{Sections~\ref{sec:univariate} and~\ref{sec:tick}: univariate kernels}} \\
power law & $0.05$ & $(1 + \tau)^{-4}$ & $10000$ & $8$ & $30$; $200$ & NNNH code \\
rectangular & $0.05$ & box $0.28$ on $(1, 3.5)$ & $60000$ & $6$ & $8$; $200$ & \texttt{tick} \\
inhibitory & $0.9$ & $-0.5\, e^{-2\tau}$ & $14000$ & $6$ & $8$; $200$ & NNNH code \\
sine base & $s(t)$ & $e^{-2\tau}$ & $3000$ & $6$ & $25$ & NNNH code \\
\multicolumn{7}{l}{\emph{Section~\ref{sec:sensitivity}: sensitivity}} \\
power law & $0.05$ & $(1 + \tau)^{-4}$ & $100000$ & $8$ & $1$ & NNNH code \\
excitatory & $0.9$ & $0.5\, e^{-2\tau}$ & $14000$ & $6$ & $1$ & NNNH code \\
inhibitory & $0.9$ & $-0.5\, e^{-2\tau}$ & $14000$ & $6$ & $1$ & NNNH code \\
\multicolumn{7}{l}{\emph{Section~\ref{sec:multivariate}: bivariate}} \\
self-inhibiting & $(0.5, 1.0)$ & $\varphi_{11} = -0.9\, e^{-5\tau}$ & $1000$ & $1.5$ & $20$ & thinning \\
 & & $\varphi_{12} = 3\, e^{-5\tau}$ & & & & \\
 & & $\varphi_{21} = 1.2\, e^{-8\tau}$ & & & & \\
 & & $\varphi_{22} = 1.5\, e^{-8\tau}$ & & & & \\
mixed & $(0.1, 0.2)$ & $\varphi_{11} = 0.3\, e^{-3\tau}$ & $10000$ & $5$ & $20$ & thinning \\
 & & $\varphi_{12} =$ box $0.28$ on $(1, 3.5)$ & & & & \\
 & & $\varphi_{21} = -0.2\, e^{-\tau}$ & & & & \\
 & & $\varphi_{22} = 0.4\, e^{-2\tau}$ & & & & \\
\multicolumn{7}{l}{\emph{Section~\ref{sec:calibration}: calibration}} \\
Table~\ref{tab:coverage} & & & & $5$ & $300$ & \texttt{hawkelm}, \texttt{tick} \\
\bottomrule
\end{tabular}

\vspace{18pt}
\caption{Settings of the \texttt{tick} learners, version 0.8.0.2, each with the lag horizon $\bar\tau$ of Table~\ref{tab:dgp}.}
\label{tab:ticksettings}
\vspace{4pt}
\small
\begin{tabular}{lp{0.68\linewidth}}
\toprule
learner & settings \\
\midrule
\texttt{HawkesEM} & $40$ bins on $[0, \bar\tau]$, $300$ iterations, tolerance $10^{-8}$ \\
\texttt{HawkesSumExpKern} & decays $(0.5, 1, 2)$, or $(0.5, 2, 8)$ for the inhibitory kernel; $\ell_2$ penalty with $C = 10^3$, accelerated gradient descent, $1000$ iterations, tolerance $10^{-10}$ \\
\texttt{HawkesBasisKernels} & $3$ basis kernels, $40$ bins on $[0, \bar\tau]$, $300$ iterations \\
\texttt{HawkesConditionalLaw} & lags from $0.1$ in steps of $0.1$, $40$ quadrature points, linear claw and quadrature methods, minimum support $0.1$, maximum lag and support $\bar\tau$ \\
\bottomrule
\end{tabular}
\end{table}

\end{document}